\documentclass[aps,pra,reprint,superscriptaddress,showkeys,floatfix,amsmath,amssymb]{revtex4-2}

\usepackage{graphicx}
\usepackage{microtype}
\usepackage{xcolor}
\usepackage{braket}
\usepackage{tikz}
\usetikzlibrary{positioning}
\usepackage{quantikz}
\usepackage[warningthreshold=.10]{resizegather}
\usepackage{xstring}
\usepackage{xurl}
\usepackage[breaklinks=true]{hyperref}
\hypersetup{
    colorlinks,
    linkcolor={red!80!black},
    citecolor={green!80!black},
    urlcolor={blue!80!black}
}
\usepackage{orcidlink}
\DeclareUnicodeCharacter{2010}{-}

\AddToHook{env/tabular/begin}{\footnotesize}

\newcommand{\APSBibLink}[1]{%
  \StrSubstitute{#1}{https://doi.org/https://doi.org/}{https://doi.org/}[\APSTarget]%
  \APSOriginalHref{\APSTarget}%
}
\AddToHook{env/thebibliography/begin}{%
  \let\APSOriginalHref\href
  \let\href\APSBibLink
}

\begin{document}

\title{Higher Order Quantum Boltzmann Machines}

\author{Mark Seebode\,\orcidlink{0009-0004-0692-915X}}
\affiliation{Department of Computer Science, LMU Munich, Munich, 80538, Bavaria, Germany}

\author{Shivang Arora}
\affiliation{Department of Computer Science, LMU Munich, Munich, 80538, Bavaria, Germany}

\author{Claudia Linnhoff-Popien\,\orcidlink{0000-0001-6284-9286}}
\affiliation{Department of Computer Science, LMU Munich, Munich, 80538, Bavaria, Germany}

\author{David Bucher\,\orcidlink{0009-0002-0764-9606}}
\email{david.bucher@aqarios.com}
\affiliation{Aqarios GmbH, Munich, 81677, Bavaria, Germany}

\author{Jonas Stein\,\orcidlink{0000-0001-5727-9151}}
\affiliation{Department of Computer Science, LMU Munich, Munich, 80538, Bavaria, Germany}

\begin{abstract}
Quantum Boltzmann Machines (QBMs) generalize classical energy-based models by replacing classical energy functions with parameterized quantum Hamiltonians. Existing QBM approaches commonly increase expressivity by adding hidden units, but this directly increases the required number of qubits and is therefore challenging for early fault-tolerant quantum computing architectures. Early work on classical Boltzmann machines by Sejnowski suggested an alternative route, showing that higher-order interactions could enable significantly faster learning of internal representations than conventional second-order models \cite{sejnowski1986higher}. Despite this potential, higher-order models have remained comparatively underexplored, partly because of the difficulties associated with their training. Motivated by advances in QBMs and the Generalized Quantum Eigenvalue Transformation (GQET), we therefore investigate how the analogous extension to higher-order interaction terms affects the performance of quantum models. We refer to the resulting model class as Higher-Order Quantum Boltzmann Machines (HOQBMs). We study this model-level extension in supervised classification tasks and discuss GQET as a potential algorithm for Gibbs-state preparation. Using a particularly efficient classical simulation of the target function implemented by GQET, we compare models incorporating third-order interactions with conventional second-order models on a synthetic dataset and the UCI Cleveland Heart Disease dataset. Our results show that higher-order interactions can reduce the number of training epochs while preserving strong expressiveness and nonlinear decision-making capabilities with fewer units and, consequently, fewer qubits.
\end{abstract}


\maketitle

\section{Introduction}\label{sec1}

Quantum Machine Learning (QML) has become an increasingly active area of research, driven by its potential to improve the efficiency, scalability, and expressiveness of Machine Learning (ML) models. Potential advantages include reduced model sizes, faster inference procedures, and lower algorithmic complexity compared with classical ML approaches~\cite{o2020quantum, amin2018quantum}. Among the proposed QML models, Quantum Boltzmann Machines (QBMs) have shown promise for learning arbitrary probability distributions while potentially offering advantages in each of these aspects~\cite{amin2018quantum, schuman2025quantum, stein2023exploring}. QBMs extend the classical Boltzmann Machine (BM) framework by incorporating quantum computation in different ways. Some formulations replace classical units with quantum bits, whereas others retain a largely classical model and employ quantum algorithms primarily to accelerate sampling. In the latter case, both the model and its parameter updates may remain classical, while only the sampling procedure is executed on a quantum device. Such hybrid approaches are nevertheless commonly referred to as QBMs.

The classical Boltzmann Machine was introduced in the 1980s by Ackley, Hinton, and Sejnowski~\cite{ackley1985learning} and has since become an important energy-based generative model. Its energy-based formulation provides a principled framework for representing complex probability distributions and establishes a natural connection to models of interacting systems commonly encountered in statistical physics~\cite{mehta2019high}.
A further generalization was introduced in the form of Higher-Order Boltzmann Machines (HOBMs), which incorporate $k$-body interaction terms. Early work suggested that such higher-order interactions could enable significantly faster learning of internal representations than conventional second-order BMs~\cite{sejnowski1986higher}. Despite these theoretical advantages, both standard and higher-order BMs have seen limited practical adoption. Training BMs on classical hardware is notoriously difficult, while in HOBMs the number of trainable parameters can increase rapidly with the interaction order, making them computationally prohibitive in many settings. Consequently, BMs have largely been superseded by deep neural networks, and research interest in classical BM variants has declined. Nevertheless, their ability to explicitly model complex probability distributions has motivated renewed interest in quantum extensions, particularly in second-order QBMs that employ quantum resources to improve efficiency, expressivity, or sampling performance.

A foundational framework for such models was established by Amin \textit{et al.}~\cite{amin2018quantum}. In their formulation, classical energy functions are replaced by quantum Hamiltonians, allowing noncommuting interaction terms to be incorporated into the model. This quantum formulation can increase the expressive capabilities of BMs and leads to training procedures based on variational bounds. However, evaluating the expectation values required during training remains computationally challenging, making efficient sampling a central problem in the practical realization of QBMs.

A range of quantum sampling approaches has therefore been proposed to approximate the Boltzmann distribution more efficiently. Quantum annealing-based methods, for example, have been explored using D-Wave systems to accelerate sampling in QBMs across several applications~\cite{schuman2025quantum, stein2023exploring, moro2023anomaly, schuman2023towards}. Although these approaches demonstrate the potential of quantum annealers for estimating model expectations, they remain subject to important limitations. In particular, parameter updates are restricted to the computational basis and sampling relies on physical thermalization processes. Moreover, noncommuting interaction terms cannot be incorporated directly into the model Hamiltonian. Current quantum annealing hardware supports problem encodings in the $\sigma^z$ basis, whereas $\sigma^x$ terms appear as part of the driver Hamiltonian used to facilitate sampling~\cite{DwaveQADocu}. Consequently, such hybrid approaches cannot fully exploit the expressive possibilities offered by QBMs with more general noncommuting interactions.

Gate-based quantum computing provides a more flexible setting for QBMs, as noncommuting interaction terms can be incorporated directly into the model Hamiltonian. Several variational approaches have been proposed in this context, including quantum imaginary time evolution~\cite{zoufal2021variational, shingu2021boltzmann} and $\beta$-variational quantum eigensolvers~\cite{huijgen2024training}. However, such methods typically rely on nested optimization procedures, which can introduce unfavorable scaling behavior, vanishing gradients~\cite{mcclean2018barren}, and a lack of rigorous performance guarantees~\cite{zoufal2021variational, de2023limitations}. Some approaches are additionally restricted to classical or diagonal Hamiltonians, limiting their applicability to genuinely quantum models~\cite{shingu2021boltzmann}. Beyond variational methods, quantum Metropolis sampling has also been investigated, although its practical applicability can be limited by challenges such as slow mixing times~\cite{temme2011quantum}. Other non-variational approaches rely on eigenstate thermalization and therefore on assumptions regarding the thermalization behavior of the underlying Hamiltonian~\cite{anschuetz2019realizing}. Thermal pure quantum states combined with classical shadows provide another alternative, but introduce a finite-size approximation whose accuracy improves for larger quantum systems~\cite{coopmans2023predicting}.

Despite these developments, QBM architectures incorporating higher-order interactions or noncommuting terms beyond those of the conventional transverse-field Ising Hamiltonian remain comparatively underexplored. Quantum annealing-based approaches are physically restricted in this regard, while gate-based research has largely focused on the sampling procedure rather than on extending the underlying model architecture. To our knowledge, the most closely related contributions are those of Kieferov{\'a} and Wiebe~\cite{kieferova2017tomography} and Zoufal \textit{et al.}~\cite{zoufal2021variational}. Kieferov{\'a} and Wiebe consider fermionic Hamiltonians containing higher-order and noncommuting interactions. These terms are primarily motivated by physics-inspired modeling considerations and are employed to improve generative training while targeting models that cannot be efficiently simulated using quantum Monte Carlo methods. Zoufal \textit{et al.} likewise introduce effective higher-order interactions by incorporating input features as additional bodies within interaction terms. Their work, however, does not systematically compare such interactions with conventional second-order architectures or investigate higher-order interactions formed exclusively among the model units. Consequently, the extent to which higher-order interactions can improve QBM expressiveness, training speed, and qubit efficiency remains largely unexplored.

This work addresses this gap by investigating whether QBM performance can be enhanced through targeted higher-order and noncommuting interaction terms rather than through additional hidden units. We refer to the resulting model class as Higher-Order Quantum Boltzmann Machines (HOQBMs). At the same time, the limitations of existing sampling approaches motivate the consideration of Gibbs-state preparation methods that avoid nested variational optimization, do not rely on assumptions about physical thermalization, and provide controllable approximation accuracy even for the small quantum systems of interest here, while remaining compatible with noncommuting Hamiltonians.

As a possible route toward realizing such models on quantum hardware, we consider Generalized Quantum Eigenvalue Transformation (GQET)~\cite{sunderhauf2023generalized}, based on Generalized Quantum Signal Processing (GQSP)~\cite{motlagh2024generalized}. Within this framework, we propose GQET for the efficient preparation of Gibbs states, as a means of approximating the required Gibbs operator without an inner variational state-preparation loop. The resulting circuit depth can therefore scale quasi-linearly with the degree of the polynomial approximation, provided that the block-encoded Hamiltonian can be implemented with only polylogarithmic overhead. For fixed inverse temperature, the required polynomial degree grows at most logarithmically with the inverse approximation error, such that the model architecture primarily affects the block-encoding cost. Higher-order interactions increase this cost by introducing additional Pauli terms, but if comparable expressivity can be achieved with fewer units, the resulting reduction in model size may partially offset this overhead in qubit requirements. Moreover, when compared with a conventional second-order model requiring a similar number of Pauli terms to reach comparable expressivity, the block-encoding depth may remain of a similar order.

To assess whether HOQBMs can improve training speed while retaining strong expressiveness and nonlinear decision-making capabilities with fewer model units and, consequently, fewer qubits, we evaluate these properties using an efficient classical simulation of the target function implemented by GQET. Experiments are conducted on a synthetic circles dataset generated using scikit-learn~\cite{scikit-learn} and on the real-world Cleveland Heart Disease dataset~\cite{asuncion2007uci}. Our results indicate that higher-order interactions provide an effective alternative to increasing the number of model units. Across the investigated configurations, HOQBMs retain strong classification performance and can outperform the considered conventional second-order baselines qualitatively while also converging in fewer training iterations.

\section{Background}\label{sec:background}

\subsection{Boltzmann Machines}

\begin{figure}[hbtp]
    \centering
    \resizebox{0.35\textwidth}{0.35\textwidth}{
    \begin{tikzpicture}[
        every node/.style={draw,circle,minimum size=8mm,inner sep=1pt},
        datanode/.style={draw,circle,fill=blue!60,minimum size=8mm},
        labelnode/.style={draw,circle,fill=red!60,minimum size=8mm},
        hiddennode/.style={draw=black!70,circle,fill=gray!60,minimum size=8mm},
        textnode/.style={draw=none,font=\small}
    ]

    \def\n{8} 
    \def\radius{2.5} 

    \foreach \i in {1,...,\n} {
        \pgfmathsetmacro{\angle}{360/\n * (\i-1)}
        \pgfmathsetmacro{\x}{\radius * cos(\angle)}
        \pgfmathsetmacro{\y}{\radius * sin(\angle)}
        
        \ifnum\i<2
            \node[labelnode] (N\i) at (\x,\y) {};
        \else 
            \ifnum\i<5
                \node[datanode] (N\i) at (\x,\y) {};
            \else
                \node[hiddennode] (N\i) at (\x,\y) {};
            \fi
        \fi
    }

    \foreach \i in {1,...,\n} {
        \foreach \j in {1,...,\n} {
            \ifnum\i<\j
                \draw[gray] (N\i) -- (N\j);
            \fi
        }
    }

    \node[textnode, above=1.5cm of N1] {Visible Units};
    \node[textnode, blue!60, above=4.4cm of N7] {Input Units};
    \node[textnode, red!60, right=0.05cm of N1] {Label Unit};
    \node[textnode, black!70, below=1.4cm of N5] {Hidden Units};

    \end{tikzpicture}
    }
    \caption{Structure of a fully connected discriminative Boltzmann machine. Visible units representing inputs are shown in blue, label units in red, and hidden units in gray.}

    \label{fig:bm_structure}
\end{figure}
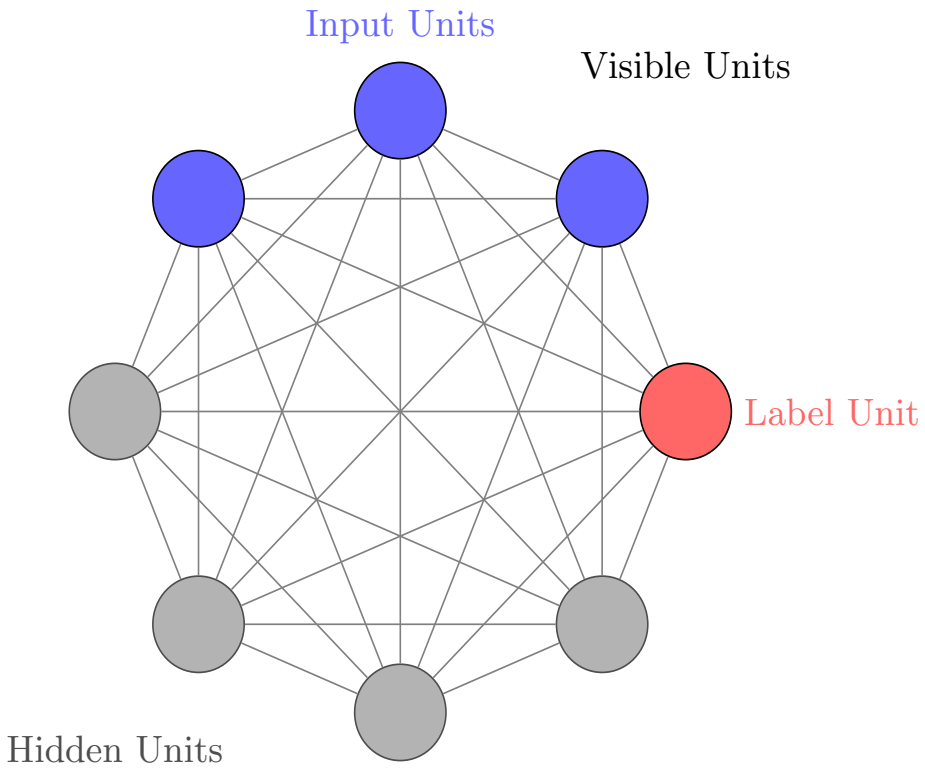

A Boltzmann Machine (BM) \cite{ackley1985learning} is a stochastic neural network with undirected connections between visible units $v = (v_1, \ldots, v_N)$ and, optionally, hidden units $h = (h_1, \ldots, h_M)$. The model assigns an energy to each joint configuration of units $s = (v,h)$ through the quadratic energy function
\begin{equation}
E(s,\theta) = \sum_{i}^{N+M} b_iz_i - \sum^{N+M}_{\substack{i,j \\ j < i}}W_{ij}z_iz_j,
\label{eq:energyclassic}
\end{equation}
where $z_i,z_j \in s$ denote arbitrary units of the combined system.

Each unit takes a binary value in $\{0,1\}$, or equivalently $\{-1,1\}$, with $b_i$ denoting its bias and $W_{ij}$ the interaction strengths between units. Collectively, these parameters are summarized in $\theta=(W,b)$. The stochastic dynamics of the model are determined by its energy function. In particular, the probability of unit $z_i$ assuming the value $1$ is given by

\begin{equation}
    p_i = \frac{1}{1+\text{exp}(-\Delta_i E(s,\theta)/T)},
\label{eq:transitionprob}
\end{equation}
where 
$$
    \Delta_i E(s,\theta) = \sum^{G}_{g \neq i}W_{ig}z_g + b_i,
$$
and $z_g$ denotes one of the $G$ units connected to $z_i$. The probability of sampling a particular configuration of the full system $s$ is then governed by the Boltzmann distribution

\begin{equation}\label{eq:BM}
P_{\theta}(s) = \frac{1}{Z} \, \exp\left( -\frac{ E(s, \theta)}{T} \right)
\end{equation}
with the partition function
$$
Z = \sum_{s \in \{0,1\}^n} \exp\left( - \frac{ E(s,\theta)}{T} \right).
$$

For classification tasks, the visible units are partitioned into input units $v^{(x)}$ and label units $v^{(y)}$. The input units $v^{(x)}$ encode a data sample $x = (x_1, \ldots, x_X)$, while the label units $v^{(y)}$ encode the corresponding label $y = (y_1, \ldots, y_Y)$, with $X+Y=N$. During inference, the input sample is clamped to $v^{(x)}$, and the model assigns probabilities to configurations of $v^{(y)}$. These probabilities reflect how strongly the features of $x$ are associated with each possible label in the training data. Accordingly, the parameters of the energy function in Eq.~\ref{eq:energyclassic} are optimized to maximize the conditional likelihood $P_{\theta}(y|x)$ of the correct label. Equivalently, training can be formulated as minimizing the negative log-likelihood:

\begin{equation}
\mathcal{L}(\theta) = - \sum_{x, y} \text{log}P_{\theta}\left(v^{(y)}|v^{(x)}\right)
\label{eq:negaitve_loglikelihood}
\end{equation}
To obtain this discriminative formulation, the input units $v^{(x)}$ can be permanently clamped to the data sample $x$ during both training and inference. Since their values are fixed, they no longer need to be treated as dynamical units of the model, such that $N = Y$, and can instead be absorbed into the effective biases of the dynamical units. Besides reducing the dynamical system to the label and hidden units, this representation also permits continuous-valued input features. Under this discriminative formulation, the energy function in Eq.~\ref{eq:energyclassic} becomes

\begin{equation}
E_{\text{disc}}(s,\theta ) = \sum_{i}^{M+N} b^{\text{eff}}_iz_i - \sum^{M+N}_{\substack{i,j \\ j < i}}W_{ij}z_iz_j,
\label{eq:disc_energy}
\end{equation}
with the effective bias being
$$
b_i^{\text{eff}} = b_i + \sum^{X}_{\substack{r}}\widetilde{W}_{ri}x_r.
\label{eq:effective_bias}
$$

For the remaining dynamical units, the weight matrix $W$ is partitioned into two components: weights $W_{ij}$ describing interactions among the dynamical units, and weights $\widetilde{W}_{ri}$ describing interactions between the the units $v^{(x)}$ clamped to $x$ and the remaining dynamical units. Here, $r$ denotes the $r$-th component of $x$. The corresponding gradient updates are then given by \cite{amin2018quantum}

\begin{equation}
\delta b_i = \eta (\langle z_i \rangle_c - \langle z_i \rangle_u)
\label{eq:gradientBias}
\end{equation}

\begin{equation}
\delta W_{ij} = \eta (\langle z_iz_j \rangle_c - \langle z_iz_j \rangle_u)
\label{eq:gradientWeights} 
\end{equation}

\begin{equation}
\delta \widetilde{W}_{ri} = \eta (\langle x_rz_i \rangle_c - \langle x_rz_i \rangle_u).
\label{eq:gradientWeightsInput} 
\end{equation}
Here, $\langle \cdot \rangle$ denotes the expectation value and $\eta$ is the learning rate. The subscript $c$ refers to the clamped phase, in which the label units $v^{(y)}$ are fixed to their target values, whereas $u$ denotes the unclamped phase, in which the label units are allowed to evolve freely.

\subsubsection{Higher-Order Boltzmann Machines}

Higher-Order Boltzmann Machines (HOBMs) generalize the second-order model by introducing higher-order interactions. Instead of restricting the BM to at most 2-body interactions, these $k$-th-order BMs allow connections involving up to $k$ units. Early work on HOBMs was motivated in part by the observation that standard second-order BMs must construct higher-order dependencies indirectly through hidden units. During learning, these hidden units are gradually recruited to form internal representations of increasingly complex patterns, a process that can require a large number of training examples and therefore proceed slowly. Higher-order interactions were proposed as a more direct way of representing such dependencies, allowing complex feature relationships to be encoded explicitly rather than being formed solely through combinations of pairwise interactions and hidden units~\cite{sejnowski1986higher}. Formally, the energy function of Eq.~\ref{eq:energyclassic} then generalizes to~\cite{sejnowski1986higher}:
\begin{align}
E(s,\theta) =
&\sum^{M+N}_{i} b_{i} z_{i} \nonumber \\
&- \frac{1}{2} \sum^{M+N}_{\substack{i,j \\ j < i}}
W_{ij} z_{i} z_{j} \nonumber \\
&- \dots \nonumber \\
&- \frac{1}{k} \sum^{M+N}_{{\substack{i_1,i_2,\dots,i_k \\ i_k<\dots< i_2 < i_1}}}
W_{i_1i_2\dots i_k}
z_{i_1} z_{i_2} \dots z_{i_k}.
\label{eq:hobm_energy}
\end{align}

As in conventional second-order BMs, the energy function can be adapted to discriminative learning tasks by clamping the input units $v^{(x)}$. Since these units are fixed by the input data, they do not need to be implemented as dynamical units. Their effect instead enters through the corresponding weights, which are scaled by the values of the clamped input features. For instance, interactions involving a single dynamical unit, either hidden or label, and up to $k$-body terms can be written as:


\begin{align}
E_{\text{disc}}(s, \theta)
&=- \frac{1}{2}\sum^{M+N}_{i}\sum^X_r W_{i,r}z_i \nonumber \\
&\quad - \frac{1}{3}\sum^{M+N}_{i} \sum^X_{\substack{r_1, r_2 \\ r_2 < r_1}} W_{i,r_1r_2}z_i \nonumber \\
&\quad - \dots \nonumber \\
&\quad - \frac{1}{k}\sum^{M+N}_{i} \sum^X_{\substack{r_1,r_2,\cdots, r_{k-1}\\  r_{k-1}<\dots<r_2<r_1}}
W_{i,r_1r_2\cdots r_{k-1}}
z_{i},
\label{eq:hobm_disc_energy_expanded}
\end{align}
with
$$
W_{i, r_1,\dots,r_{k-1}}
:=
\widetilde{W}_{i, r_1,\dots,r_{k-1}}
x_{r_1} \cdots x_{r_{k-1}}.
$$
The complete energy function is obtained by combining the contributions among dynamical units according to Eq.~\ref{eq:hobm_energy} with the input-dependent terms defined analogously to Eq.~\ref{eq:hobm_disc_energy_expanded}.

The gradient updates are modified accordingly for order-$k$ interactions. To avoid excessively lengthy expressions, we present only the update for input-dependent interactions involving a single dynamical unit. The corresponding updates for interactions with multiple dynamical units follow analogously:

\begin{equation}
\delta b_i = \eta \left(\langle z_i \rangle_c - \langle z_i \rangle_u\right)
\label{eq:gradientBiasHOBM}
\end{equation}

\begin{equation}
\delta W_{i_1i_2 ... i_k}
= \eta \Big(\langle z_{i_1}z_{i_2}...z_{i_k} \rangle_c \,- \langle z_{i_1}z_{i_2}...z_{i_k} \rangle_u\Big)
\label{eq:gradientWeightsHOBM} 
\end{equation}

\begin{equation}
\delta \widetilde{W}_{r_1r_2 ... r_{k-1},i}
= \eta \Big(\langle x_{r_1}x_{r_2}...x_{r_{k-1}}z_i \rangle_c \,- \langle x_{r_1}x_{r_2}...x_{r_{k-1}}z_i \rangle_u\Big)
\label{eq:gradientWeightsHOBM2} 
\end{equation}
While the learning rule therefore extends naturally to higher-order interactions, the number of possible interaction parameters grows rapidly with the interaction order. For $X + Y =N$ visible and $M$ hidden units, the number of distinct $k$-body interactions is $\binom{N+M}{k}$, since each interaction corresponds to a distinct choice of $k$ units. For fixed $k$, this number scales asymptotically as $\mathcal{O}\left((N+M)^k\right)$. Thus, the increased representational flexibility provided by higher-order interactions comes at the cost of a rapidly growing number of possible connections and trainable parameters~\cite{sejnowski1986higher}.

\subsubsection{Quantum Boltzmann Machines}
\label{sec:background:qbm}

Quantum Boltzmann Machines (QBMs)~\cite{amin2018quantum, benedetti2017quantum} can be formulated as quantum generalizations of BMs, in which classical binary units are replaced by qubits. For the remainder of this work, the term QBM refers to models of this form. Importantly, this generalization extends not only the representation of the model state but also the class of energy functions that can be described. Classical BM energy functions are included as a special case, while quantum Hamiltonians may additionally contain noncommuting operators without a direct classical analogue. This additional freedom can increase the expressivity of a fixed model architecture, allowing more complex correlations to be represented without necessarily increasing the number of units~\cite{amin2018quantum, 2024arXiv241016363T, demidik2025expressive}. Since qubits can exist in superpositions of basis states, the state of an $N$-qubit system is described by a vector in a $2^N$-dimensional Hilbert space, whereas operations and observables acting on these states are represented by matrices. Accordingly, the scalar classical energy function is generalized to a quantum Hamiltonian, which assigns an energy structure to the system through the qubits and their interactions. Its eigenvalues define the possible energy levels of the model, with the corresponding eigenvectors describing the associated quantum states. Instead of classical variables $z_i$, the model is therefore given by corresponding observables acting on qubits. For measurements in the computational basis, this observable is the Pauli-$Z$ operator $\sigma_i^z$, whose measurement outcomes likewise correspond to $+1$ and $-1$:

\begin{equation}
\sigma^z_i \equiv \underbrace{I \otimes \cdots \otimes I}_{i -1}\otimes \sigma_z \otimes  \underbrace{I \otimes \cdots \otimes I}_{M+N-i}
\label{eq:sigmaza} 
\end{equation}

For a $Z$-only Hamiltonian, the energy values are encoded as diagonal entries, whose positions are determined by the tensor-product structure. The resulting Hamiltonian takes the following form:

\begin{equation}
H = - \sum^{M+N}_ib_i\sigma^z_i - \sum^{M+N}_{\substack{i,j \\ j < i}}W_{ij}\sigma^z_i\sigma^z_j
\label{eq:qbm_hamil} 
\end{equation}
In order to extend the model beyond the diagonal $Z$-only formulation, off-diagonal terms can be included. For instance, including Pauli-$X$ and Pauli-$Y$ operators can yield

\begin{equation}
H = - \sum^{M+N}_i\gamma_i\sigma^y_i - \sum^{M+N}_i\Gamma_i\sigma^x_i- \sum^{M+N}_ib_i\sigma^z_i - \sum^{M+N}_{\substack{i,j \\ j < i}}W_{ij}\sigma^z_i\sigma^z_j.
\label{eq:qbm_hamilextended1} 
\end{equation}

For supervised learning, the input features are incorporated into the QBM through input-dependent effective biases, analogous to the discriminative formulation in Eq.~\ref{eq:disc_energy}~\cite{amin2018quantum}. The resulting Hamiltonian is

\begin{equation}
H = - \sum^{M+N}_i \gamma_i \sigma^y_i
- \sum^{M+N}_i \Gamma_i \sigma^x_i
- \sum^{M+N}_i b^{\text{eff}}_i \sigma^z_i
- \sum^{M+N}_{\substack{i,j \\ j < i}} W_{ij}\sigma^z_i\sigma^z_j,
\label{eq:qbm_hamilextended2}
\end{equation}
where the effective bias of each dynamical unit is given by

$$
b^{\text{eff}}_i
=
b_i + \sum^X_r \widetilde{W}_{ri} x_r.
$$
Thus, each input sample modifies the Hamiltonian through its effective biases and thereby induces a corresponding conditional model distribution. The parameters $\theta$ are then trained by minimizing the negative log-likelihood of the observed labels conditioned on the input data,
\begin{equation}
\mathcal{L}(\theta)
=
- \sum_{x,y}
\log \left(
\frac{
\mathrm{Tr}\left[\Lambda_{v^{(y)}} e^{-H_{v^{(x)}}}\right]
}{
\mathrm{Tr}\left[e^{-H_{v^{(x)}}}\right]
}
\right).
\label{eq:qbm_loss}
\end{equation}
Here, $H_{v^{(x)}}$ denotes the Hamiltonian with clamped input units $v^{(x)}$, while $\Lambda_{v^{(y)}}$ denotes the projector onto the corresponding output state $v^{(y)}$.

However, introducing noncommuting off-diagonal terms, makes the exact loss gradient nontrivial, since $H$ and $\partial_\theta H$ generally do not commute and therefore $\partial_\theta e^{-H} \neq -e^{-H}\partial_\theta H$, preventing its direct evaluation from simple Gibbs-state expectation values~\cite{amin2018quantum}. To circumvent this difficulty, one may instead invoke the Golden--Thompson inequality to minimize an upper bound on the loss function in Eq.~\ref{eq:qbm_loss}, yielding a new loss function~\cite{amin2018quantum}:

\begin{equation}
\widetilde{\mathcal{L}}(\theta)
=
- \sum_{x,y}
\log \left(
\frac{
\mathrm{Tr}\left[e^{-H_{v^{(x)},v^{(y)}}}\right]
}{
\mathrm{Tr}\left[e^{-H_{v^{(x)}}}\right]
}
\right).
\label{eq:qbm_bounded_loss}
\end{equation}
Minimizing this bounded objective yields gradient-based parameter updates of the form
\begin{equation}
\delta b_i = \eta \left(\langle \sigma_i \rangle_c - \langle \sigma_i \rangle_u\right),
\label{eq:gradientBiasHOQBM_quantum}
\end{equation}

\begin{equation}
\delta W_{ij}= \eta \left(\langle \sigma_{i}\sigma_{j} \rangle_c - \langle \sigma_{i}\sigma_{j} \rangle_u\right),
\label{eq:gradientWeightsHOQBM_quantum}
\end{equation}
and
\begin{equation}
\delta \widetilde{W}_{ri}= \eta \left(\langle x_r\sigma^z_{i} \rangle_c - \langle x_r\sigma^z_{i} \rangle_u\right),
\label{eq:gradientInputWeightsHOQBM_quantum}
\end{equation}
where $\sigma \in \{\sigma^z,\sigma^x,\sigma^y\}$ denotes the Pauli operator.

Applying the Golden-Thompson inequality introduces an important limitation. The resulting gradient updates may require expectation values in the $\sigma^x$ and $\sigma^y$ bases. However, in this bound-based formulation, the clamped phase is obtained by projecting the visible units onto the observed $\sigma^z$-basis state $\ket{v^{(y)}}$~\cite{amin2018quantum}, yielding an effective Hamiltonian on the remaining hidden units,

\begin{equation}
    H_{v^{(y)}}=(\bra{v^{(y)}} \otimes I_h) H (\ket{v^{(y)}} \otimes I_h),
\end{equation}
where $I_h$ denotes the identity on the hidden-unit subsystem. Consequently, off-diagonal terms acting on visible units vanish during the clamped phase and therefore cannot be optimized using these gradient updates. Such terms may instead be treated as hyperparameters, while the corresponding off-diagonal terms on hidden units remain trainable~\cite{amin2018quantum}.

QBMs can be computationally expensive to evaluate, as training requires sampling from both clamped and unclamped Hamiltonians for each input, similar to classical Boltzmann Machines. This cost can be reduced by using a semi-restricted connectivity structure, in which hidden--hidden interactions are removed while visible--visible interactions are retained. As a result, the hidden units decouple in the clamped phase, allowing the corresponding expectation values to be evaluated analytically. This reduces the sampling complexity while preserving greater representational power than classical RBMs~\cite{amin2018quantum}.

\subsection{Gibbs State Preparation}
\label{sec:gibbs}

Sampling plays a central role in BM training, since the parameter updates in Eqs.~\ref{eq:gradientBias}, \ref{eq:gradientWeights}, and \ref{eq:gradientWeightsInput} depend on expectation values with respect to the model distribution. In classical BMs, these expectation values are commonly approximated using Markov chain Monte Carlo methods such as Gibbs sampling. Gibbs sampling generates samples by repeatedly updating individual units according to their conditional probability given the current states of the remaining units. After sufficient equilibration, the resulting samples approximate the Boltzmann distribution and can therefore be used to estimate the required expectation values~\cite{ackley1985learning}. However, obtaining sufficiently equilibrated samples can be computationally expensive, as the underlying Markov chain may exhibit slow mixing. In such cases, a large number of sampling steps may be required before the generated samples adequately represent the target distribution~\cite{NEURIPS2021_2aedcba6}.

For QBMs, the corresponding thermal distribution is represented by the quantum Gibbs state~\cite{benedetti2017quantum}

\begin{equation}
\rho = \frac{e^{-\beta H}}{\operatorname{Tr}[e^{-\beta H}]}.
\label{eq:QBM_gibbs_distribution}
\end{equation}
In contrast, the inclusion of noncommuting terms allows QBMs to represent more general quantum Hamiltonians than their classical counterparts, potentially increasing their expressive power. At the same time, evaluating such models requires access to expectation values of the corresponding Gibbs state. Quantum Gibbs-sampling methods therefore aim to prepare or approximate this state efficiently, seeking to exploit the richer model structure while reducing the computational cost associated with its evaluation.

Several approaches have been proposed for this task, each with different limitations. Quantum annealing-based methods are constrained by the interactions supported by the underlying hardware and rely on physical thermalization~\cite{DwaveQADocu}. Variational methods offer greater flexibility, but typically introduce additional optimization overhead and may suffer from unfavorable scaling, vanishing gradients, and limited performance guarantees. Some formulations are further restricted to diagonal Hamiltonians~\cite{zoufal2021variational,shingu2021boltzmann,huijgen2024training,mcclean2018barren,de2023limitations}. Other approaches can depend on mixing or thermalization assumptions, or introduce finite-size approximation errors~\cite{temme2011quantum,anschuetz2019realizing,coopmans2023predicting}.

The approach considered in this work follows a different strategy. Rather than obtaining the thermal distribution through sampling dynamics or variational optimization, it exploits the fact that the Gibbs state is determined by the Gibbs operator $e^{-\beta H}$. However, unlike the unitary time-evolution operator $e^{-\mathbf{i}Ht}$, $e^{-\beta H}$ is generally non-unitary and therefore cannot be directly implemented by a quantum circuit. Therefore, the central computational task is to approximate this matrix function.

A possible approach for efficiently implementing such operators is the Generalized Quantum Eigenvalue Transformation (GQET)~\cite{sunderhauf2023generalized}. GQET combines ideas from Quantum Eigenvalue Transformation~\cite{gilyen2018quantum} and Generalized Quantum Signal Processing (GQSP)~\cite{motlagh2024generalized} to provide a general framework for applying functions of Hermitian operators on a quantum computer. Given a Hamiltonian $H$ with spectral decomposition $ H = \sum_i \lambda_i |u_i\rangle \langle u_i|$, a function of the operator is defined through its action on the eigenvalues as

$$
f(H) = \sum_i f(\lambda_i) |u_i\rangle \langle u_i|.
$$
In other words, applying $f(H)$ maps each eigenvalue $\lambda_i$ of $H$ to $f(\lambda_i)$ while leaving the corresponding eigenvectors unchanged. This property makes it possible to implement matrix functions by designing transformations that act directly on the spectrum of the Hamiltonian.

Let $U$ be a Hermitian block encoding~\cite{gilyen2018quantum} of the normalized Hamiltonian $H/\alpha$, with $\alpha \geq \|H\|$, and let

$$
p(\lambda) = \sum_{n=0}^{d} a_n \mathcal{T}_n(\lambda)
$$
be a degree-$d$ polynomial expressed in the Chebyshev basis. Defining the corresponding polynomial on the unit circle as

$$
\mathcal{P}(\mathbf{z}) = \sum_{n=0}^{d} a_n \mathbf{z}^n,
$$
GQET can implement the transformation $p(H/\alpha)$ whenever the corresponding GQSP polynomial satisfies

$$
\max_{|\mathbf{z}|=1} |\mathcal{P}(\mathbf{z})| \leq 1.
$$

To apply GQSP, the eigenvalues of the normalized Hamiltonian $H/\alpha$ must first be encoded into a form that can be manipulated by the signal-processing sequence. This is achieved by qubitizing its block encoding $U$, which constructs a unitary signal operator whose eigenphases are directly related to the eigenvalues of $H/\alpha$. For this purpose, the reflection operator is defined as

$$
    \mathcal{R} = \begin{pmatrix}
 I_{F\times F}&  0 \\
0  & -I_{\frac{T}{F} \times \frac{T}{F}}
 \end{pmatrix},
$$
where $F$ has the same dimension as $H$ and $T$ denotes the dimension of its block encoding. Combining this reflection with the block encoding yields the qubitized signal operator $\mathcal{R}U$. Its eigenphases encode the eigenvalues of $H/\alpha$, thereby providing the representation required for GQSP to implement the desired polynomial transformation~\cite{sunderhauf2023generalized}. The signal-processing circuit subsequently requires a zero-controlled version of this operator, denoted by $\widetilde{\mathcal{R}U}$, which can be implemented as~\cite{sunderhauf2023generalized}:

\begin{equation}
\begin{quantikz}[column sep=0.4cm, row sep=0.25cm]
\lstick{} & \qw & \octrl{1} & \qw & \midstick[3]{=} & \qw & \octrl{1} & \gate{-Z} & \gate{-Z} & \qw \\
\lstick{} & \qwbundle{\frac{T}{F}} & \gate{\mathcal{R}U} & \qw & & \qwbundle{\frac{T}{F}} & \gate{U} & \octrl{-1} & \qw & \qw \\
\lstick{} & \qwbundle{F} & \qw & \qw & & \qwbundle{F} & \qw & \qw & \qw & \qw 
\end{quantikz}
\label{eq:anticontrolled_qubitisation}
\end{equation}
GQSP then interleaves this as the signal operator combined with single-qubit signal-processing rotations of the form

\begin{equation}
 R(\omega, \phi, \xi) = \begin{pmatrix}
 e^{\mathbf{i}(\xi+\phi)}\text{cos}(\omega)&  e^{\mathbf{i}\phi}\text{sin}(\omega) \\
 e^{\mathbf{i}\xi}\text{sin}(\omega)  & -\text{cos}(\omega
 )
 \end{pmatrix} \otimes I.
\label{eq:GSPR}
\end{equation} 
For a degree-$d$ polynomial, the resulting GQSP sequence then takes the form

\begin{equation}
\mathcal{U}_{\mathrm{GQSP}}
=
\left[
\prod_{j=1}^{d}
R(\omega_j,\phi_j,0),
\widetilde{\mathcal{R}U}
\right]
R(\omega_0,\phi_0,\xi),
\label{eq:gqsp_sequence}
\end{equation}
where the rotation angles are chosen according to the polynomial transformation to be implemented. Projection onto the signal-processing ancilla $s$ and the $a$ block-encoding ancillas $A$ then yields the desired polynomial eigenvalue transformation~\cite{sunderhauf2023generalized},

\begin{equation}
\left(
\bra{0}_{s}\bra{0^{a}}_{A}
\right)
\mathcal{U}_{\mathrm{GQSP}}
\left(
\ket{0}_{s}\ket{0^{a}}_{A}
\right)
=
p(H/\alpha).
\label{eq:GQET_projection}
\end{equation}

For Gibbs-state preparation, $p$ is chosen as a polynomial approximation of the non-unitary imaginary-time evolution operator such that

\begin{equation}
p(H/\alpha)
\approx
c,e^{-\beta H/2},
\label{eq:GQET_gibbs_operator}
\end{equation}
where $\alpha\geq|H|$ is the block-encoding normalization and $c$ is a scaling factor chosen such that the corresponding GQSP polynomial satisfies the required boundedness condition. In this way, GQET provides an approximation of the Gibbs operator needed to construct the Gibbs state.

To obtain the actual thermal state itself, the transformation is applied to one half of a maximally entangled state. Let $S$ denote the $n$-qubit system register and $P$ an equally sized purification register. They are initialized in

\begin{equation}
\ket{\Phi}_{SP}
=
\frac{1}{\sqrt{D}}
\sum_{i=0}^{D-1}
\ket{i}_{S}\ket{i}_{P},
\qquad \textnormal{with }
D=2^n.
\label{eq:maximally_entangled_gibbs}
\end{equation}
Conditioned on the successful projection of the signal-processing and block-encoding ancillas, applying the GQET transformation to the system register produces\cite{sunderhauf2023generalized, tong2021fast}

\begin{equation}
\ket{\Psi_{\beta}}
=
\frac{
\left(e^{-\beta H/2}\otimes I\right)\ket{\Phi}_{SP}
}{
\sqrt{Z/D}
},
\qquad
Z=\operatorname{Tr}\left[e^{-\beta H}\right].
\label{eq:gibbs_purification}
\end{equation}
This state is a purification of the desired Gibbs state. Tracing out the purification register, therefore, gives

\begin{equation}
\operatorname{Tr}_{P}
\left[
\ket{\Psi_{\beta}}\bra{\Psi_{\beta}}
\right]
=
\frac{e^{-\beta H}}
{\operatorname{Tr}\left[e^{-\beta H}\right]}
=
\rho.
\label{eq:GQET_gibbs_state}
\end{equation}
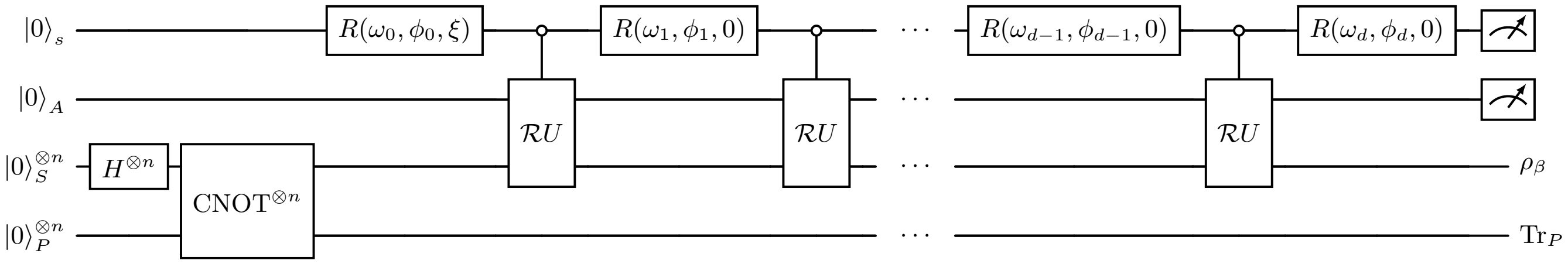
\begin{figure*}[t]
\centering
\resizebox{\textwidth}{!}{%
\begin{quantikz}[column sep=0.16cm, row sep=0.3cm]
\lstick{$\ket{0}_s$}
& \qw
& \qw
& \gate{R(\omega_0,\phi_0,\xi)}
& \qw
& \octrl{1}
& \qw
& \gate{R(\omega_1,\phi_1,0)}
& \qw
& \octrl{1}
& \qw
& \hspace{0.3cm}\cdots\hspace{0.3cm}\qw
& \gate{R(\omega_{d-1},\phi_{d-1},0)}
& \qw
& \octrl{1}
& \qw
& \gate{R(\omega_d,\phi_d,0)}
& \qw
& \meter{}
\\
\lstick{$\ket{0}_A$}
& \qw
& \qw
& \qw
& \qw
& \gate[wires=2]{\mathcal{R}U}
& \qw
& \qw
& \qw
& \gate[wires=2]{\mathcal{R}U}
& \qw
& \hspace{0.3cm}\cdots\hspace{0.3cm}\qw
& \qw
& \qw
& \gate[wires=2]{\mathcal{R}U}
& \qw
& \qw
& \qw
& \meter{}
\\
\lstick{$\ket{0}^{\otimes n}_{S}$}
& \gate{H^{\otimes n}}
& \gate[wires=2]{\mathrm{CNOT}^{\otimes n}}
& \qw
& \qw
& \qw
& \qw
& \qw
& \qw
& \qw
& \qw
& \hspace{0.3cm}\cdots\hspace{0.3cm}\qw
& \qw
& \qw
& \qw
& \qw
& \qw
& \qw
& \rstick{$\rho_\beta$}
\\
\lstick{$\ket{0}^{\otimes n}_{P}$}
& \qw
& \qw
& \qw
& \qw
& \qw
& \qw
& \qw
& \qw
& \qw
& \qw
& \hspace{0.3cm}\cdots\hspace{0.3cm}\qw
& \qw
& \qw
& \qw
& \qw
& \qw
& \qw
& \rstick{$\operatorname{Tr}_{P}$}
\end{quantikz}
}

\caption{General GQEVT-based Gibbs-state preparation circuit for an
$n$-qubit Hamiltonian $H$. The system register $S$ is maximally entangled
with an equally sized purification register $P$. GQSP rotations are
interleaved with the qubitized block-encoding $\mathcal{R}U$ to implement
the desired polynomial eigenvalue transformation on $S$. Conditioned on
successful projection of the GQEVT ancillas, tracing out $P$ yields the
Gibbs state $\rho_\beta$.}
\label{fig:GQET_gibbs_general}

\end{figure*}
Thus, the complete GQET Gibbs-state-preparation procedure consists of block-encoding and qubitizing the Hamiltonian, applying a GQSP sequence that approximates $e^{-\beta H/2}$, and applying this transformation to one half of a maximally entangled state. Successful projection of the GQET ancillas then yields a purification of the Gibbs state, while expectation values with respect to $\rho$ can be obtained through measurements of the system register. A circuit representation of this procedure is shown in Fig.~\ref{fig:GQET_gibbs_general}.

The resources required for this procedure are determined jointly by the polynomial degree and the cost of the underlying block encoding. For a bounded and shifted exponential, an approximation error $\epsilon\in(0,\frac{1}{2}]$ can be achieved by a polynomial satisfying~\cite{gilyen2018quantum}

$$
\left|
e^{-\beta(1-\lambda)}-p(\lambda)
\right|_{[-1,1]}
\leq
\epsilon.
$$
The required polynomial degree scales as~\cite{gilyen2018quantum}

\begin{equation}
d =
O\!\left(
\sqrt{
\max\!\left\{
\beta,
\log\!\left(\frac{1}{\epsilon}\right)
\right\}
\log\!\left(\frac{1}{\epsilon}\right)}
\right).
\label{eq:gibbs_polynomial_degree}
\end{equation}

The resource requirements of the GQET-based Gibbs-state preparation can be separated into circuit width, quantum circuit depth, and classical preprocessing. For a Hamiltonian acting on $n$ system qubits whose block encoding requires $a$ ancillary qubits, GQET introduces one additional signal-processing ancilla, resulting in $n+a+1$ qubits for the eigenvalue transformation~\cite{sunderhauf2023generalized}. Gibbs-state preparation further requires the $n$-qubit purification register introduced in Eq.~\ref{eq:maximally_entangled_gibbs}, giving a total width of $2n+a+1 $ qubits. The block-encoding contribution $a$ depends on the Hamiltonian structure and its implementation. In particular, a fully connected Hamiltonian containing interactions up to order $k$ can contain $L=O(n^k)$ terms. For the Pauli-sum Hamiltonians considered here, the required block encoding can naturally be realized through the standard Linear Combination of Unitaries (LCU) construction, which is commonly employed together with qubitization and QSP-based algorithms~\cite{Low2019hamiltonian,gilyen2018quantum}. LCU constructions exhibit a width--depth trade-off, such that additional ancillary qubits can be used to reduce circuit depth. Explicit Pauli-string constructions provide tunable space--time trade-offs for state preparation and the \textsc{Select} operation~\cite{zhang2024circuit}, while parallelized schemes can further reduce the \textsc{Select} depth through additional workspace and commuting operator groups~\cite{boyd2023low}. More specialized approaches, such as ~\cite{della2025efficient}, can even realize constant-depth \textsc{Select} operations for certain structured spin Hamiltonians at the cost of a linear number of ancillary qubits.

The additional width required by such shallower block encodings should, however, be considered together with the number of system qubits required by the model architecture. Assuming, as a coarse comparison, that similar numbers of independently trainable Pauli terms provide comparable representational capacity, higher-order models can realize a given number $L$ of interaction terms using fewer units than models restricted to second-order interactions. Since the number of available Pauli terms scales as $O(n^k)$ for fully connected interactions up to order $k$, higher-order models can realize a fixed number of interaction terms using fewer system qubits than models restricted to second-order interactions. The corresponding reduction also applies to the purification register, which contains one qubit for each system qubit. Consequently, when architectures are compared at a similar number of trainable terms rather than at a fixed number of units, the smaller system and purification registers of a higher-order model can partially compensate for the additional ancillary qubits used to reduce the block-encoding depth.

The quantum circuit depth is determined by the polynomial degree $d$ and the cost of each qubitized query. A degree-$d$ transformation requires $d$ queries to the block encoding $U$, or its controlled form, and correspondingly $d$ applications of the qubitized signal operator $\mathcal{R}U$. Denoting the depth of one such application by $D_{\mathcal{R}U}$, the total depth therefore scales as $O(dD_{\mathcal{R}U})$. The Pauli-LCU construction of~\cite{zhang2024circuit}, for example, allows additional ancillary qubits to be exchanged for reduced depth and can approach polylogarithmic block-encoding depth. For implementations in which $D_{\mathcal{R}U}$ is consequently polylogarithmic, the overall GQET depth can therefore be regarded as quasi-linear in $d$, up to polylogarithmic factors associated with the block encoding.

Finally, the signal-processing angles are obtained through classical preprocessing. In contrast to standard QSP, GQSP permits complex polynomials without a fixed parity constraint, while the corresponding phase factors can be determined in almost linear time $\tilde{O}(d)$ in the polynomial degree~\cite{motlagh2024generalized,sunderhauf2023generalized}. Overall, the polynomial degree $d$ therefore governs both the number of GQET queries and the classical preprocessing cost, whereas the width and depth of each quantum query are determined by the chosen block-encoding implementation and its associated width--depth trade-off.

\section{Methods}

\subsection{Higher Order Quantum Boltzmann Machines}

Traditional approaches to increasing the expressive capacity of classical BMs and QBMs typically rely on increasing the number of hidden units to match the complexity of the learning task. In this work, we instead introduce a targeted extension of QBMs to Higher-Order QBMs (HOQBMs), where expressivity is increased through quantum correlations and higher-order interaction structures rather than through additional hidden units. This allows the number of required qubits to remain small while still permitting a comparatively large number of trainable parameters. Analogously to classical BMs and their higher-order extensions, we formalize this generalization by including $k$-body interaction terms in the QBM Hamiltonian.

\begin{equation}
H_k(q_1, q_2, \cdots, q_k) =  \sum_{i_1,i_2,\cdots,i_k}W_{i_1,i_2,\cdots,i_k}\sigma^{q_1}_{i_1}\sigma^{q_2}_{i_2} \cdots\sigma^{q_k}_{i_k},
\end{equation}
where the operators $q_{1,\ldots,k} \in {x,y,z}$ define the interaction basis. The full Hamiltonian is then constructed as a weighted sum over interaction orders,

\begin{equation}
H_{\mathrm{gen}}
=
H_1\!\left(q_1^{(1)}\right)
-
\sum_{r=2}^{k}
\frac{1}{r}
H_r\!\left(
q_1^{(r)},\ldots,q_r^{(r)}
\right).
\end{equation}
which mirrors the structure of classical HOBMs while enabling noncommuting quantum interactions. For each interaction term $H_r$, the operators $q^{(r)}_{1,\ldots,r}$ can be chosen independently according to the model architecture, allowing different combinations such as $ZZ$, $XX$, or $XZX$. As outlined in Sec.~\ref{sec:background:qbm}, connections involving visible units are restricted to purely $\sigma^z$-interactions since Golden--Thompson training is used. In the supervised setting, this allows us to define a discriminative Hamiltonian analogously to the classical BM case up to $k = k_{\tau} + k_{\kappa}$-bodies as

\begin{equation}
H_{\text{disc}} = \frac{1}{k}
\sum_{\substack{i_1,i_2, \cdots, i_{k_{\tau}} \\ i_{k_{\tau}} < \cdots < i_2 < i_1}}
\sum_{\substack{ r_1, \cdots, r_{k_{\kappa}}\\  r_{k_{\kappa}} < \cdots < r_1}}
\widetilde{W}_{r_1, \cdots, r_{k_{\kappa}}}\sigma^{z}_{i_1}\sigma^{z}_{i_2} \cdots\sigma^{z}_{i_{k_{\tau}}}
\label{eq:qbm_hamilextended3} 
\end{equation}
where the effective interaction weights are defined as

\begin{equation}
\widetilde{W}_{r_1, \cdots, r_{k_{\kappa}}} = W_{r_1, \cdots, r_{k_{\kappa}}} x_{r_1}\cdots x_{r_{k_{\kappa}}}
\label{eq:qbm_hamilextended_Wdilde} 
\end{equation}
and incorporate the corresponding input features into the interaction strengths. Combining these input-dependent discriminative terms with the generative contributions of the dynamical units yields the full Hamiltonian,

\begin{equation}
H = H_{\textnormal{gen}} - H_{\textnormal{disc}}
\label{eq:qbm_hamilextended4}.
\end{equation}

This flexibility allows the model to incorporate a broad range of interaction structures among label and hidden units, as well as interactions with the input itself, thereby further increasing its expressive capacity. Moreover, as hypothesized in Ref.~\cite{sejnowski1986higher}, this expanded set of higher-order interactions may enable faster learning of internal representations by representing higher-order dependencies more directly. Combining higher-order interactions with different operator choices also allows the number of trainable parameters to increase substantially without requiring a proportional increase in the number of qubits. This is especially advantageous in the early fault-tolerant quantum era, where quantum hardware remains limited in qubit count~\cite{bharti2022noisy}, but may still support increasingly complex interaction patterns. Consequently, HOQBMs provide a framework in which model expressivity is enhanced through interaction design rather than system size. We therefore investigate how far expressivity can be enhanced while keeping the number of units, and consequently the number of qubits, minimal, and analyze the resulting effects on training speed and classification accuracy.

\subsection{HOQBM implementation using GQET}

As HOQBMs allow the number of qubits to remain small while enabling a comparatively large parameter count through noncommuting and higher-order interactions, an efficient framework for preparing the required Gibbs states is essential. For this purpose, we discuss Generalized Quantum Eigenvalue Transformation (GQET), with Generalized Quantum Signal Processing (GQSP) serving as the underlying computational framework, as a potential Gibbs-state preparation algorithm.

The transformation can be realized by approximating the target function $e^{-\beta \lambda}$ using a Chebyshev polynomial expansion. This yields a polynomial $\mathcal{P}(\mathbf{z})$ whose coefficients determine the sequence of rotation angles used in the signal-processing circuit. These angles can be computed numerically in almost linear time $\tilde{\mathcal{O}}(d)$~\cite{sunderhauf2023generalized}. Since our QBM is already formulated as a Hermitian operator, GQET is suitable for using the Hamiltonian $H$ directly as the signal operator. After block-encoding
and qubitising $H$, we can prepare the necessary Gibbs-state as presented in Sec.~\ref{sec:gibbs}.

\begin{figure*}[t]
\centering
\resizebox{\textwidth}{!}{%
    \input{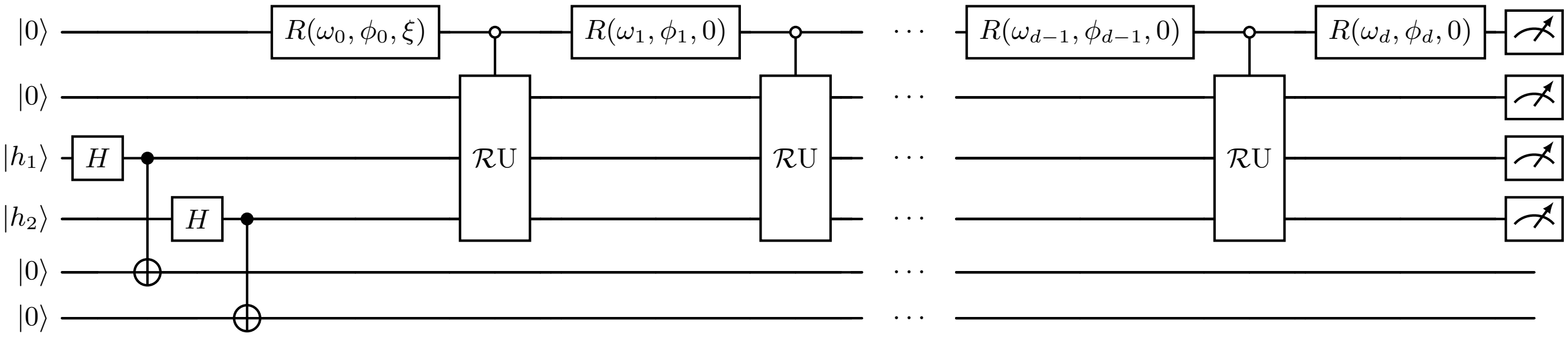}
}
\caption{GQET circuit for calculating the expectation values of a discriminative QBM with 2 label and 2 hidden units in the clamped phase. The first two qubits serve as the ancilla qubits for the GQET and the block encoding of $H$. The following two qubits are used to measure the expectation values for both hidden units and the final two qubits are auxiliary qubits to purify the Gibbs state. The $\mathcal{R}$ unitary is used for qubitization.}
\label{fig:GQSP_circ}
\end{figure*}
An exploratory circuit for a four-unit discriminative QBM with two hidden and two label units in the clamped phase is shown in Fig.~\ref{fig:GQSP_circ}. The last two auxiliary qubits are used to purify the Gibbs state. 
Its approximation degree and resulting circuit depth follow directly from Eq.~\ref{eq:gibbs_polynomial_degree} and $O(dD_{\mathcal{R}U})$

A key advantage of this construction is that it avoids the inner variational state-preparation procedure required by variational Gibbs-state preparation methods~\cite{zoufal2021variational,shingu2021boltzmann}. In these approaches, each update of the QBM Hamiltonian parameters changes the target Gibbs state and therefore requires a parameterized quantum circuit to be evolved or re-adjusted through a sequence of variational updates before the model gradient can be evaluated. In contrast to variational Gibbs-state preparation, the GQSP angles are determined by a polynomial approximation of the Gibbs operator and can therefore be reused while the Hamiltonian remains within the spectral range for which this polynomial was constructed. During training, however, changes in the parameters $\theta$ modify the Hamiltonian $H_\theta$ and can increase its spectral norm beyond the bounds allowed by the GQSP requirement $|\mathcal{P}(\mathbf{z})|\leq1$, which in turn requires suitable rescaling. To prevent this, the parameter norm is monitored classically and the Hamiltonian is rescaled once a chosen threshold is exceeded. For a Pauli Hamiltonian with $M$ trainable interaction terms, $|H_\theta|\leq\sqrt{M}|\theta|_2$, which allows the threshold on $|\theta|_2$ to be chosen according to the desired maximum Hamiltonian scale. If the threshold is exceeded, the parameters are normalized and the removed scale is incorporated into the exponential, such that

$$
e^{-\beta H_\theta}=e^{-\beta \zeta H_{\theta/ \zeta}}.
$$
The polynomial and corresponding GQSP angles therefore only need to be recomputed when the Hamiltonian scale changes, rather than for every training sample or parameter update. This recomputation can be performed with quasi-linear complexity $\tilde{O}(d)$ in the polynomial degree.

Beyond avoiding repeated variational state-preparation updates, GQET provides a transparent relation between approximation accuracy and circuit complexity. Compared with variational Gibbs-state preparation approaches~\cite{zoufal2021variational,shingu2021boltzmann}, the transformation introduces only one additional signal-processing ancilla beyond those required for block encoding and purification, while the approximation error can be controlled directly through the polynomial degree \(d\). Since \(d\) also determines the number of signal-operator applications, the resulting circuit depth can be adjusted in a controlled manner. This provides a predictable accuracy--resource tradeoff without relying on the expressivity or re-optimization of a variational ansatz. Variational approaches that avoid purification can reduce qubit requirements, but may be restricted in the class of Hamiltonians they can treat~\cite{shingu2021boltzmann}. If comparable expressivity can be achieved with fewer units through higher-order interactions, HOQBMs may likewise reduce the overall qubit requirements of GQET-based implementations. At the same time, when compared with second-order models requiring a similar number of Pauli terms, this reduction in width need not necessarily be accompanied by a corresponding increase in block-encoding depth.

\subsection{Choice of suitable Terms}
\label{sec:term_choice}

\begin{table}[t]
\centering
\caption{Chosen Pauli-interaction terms, following the discussion in Section~\ref{sec:term_choice}. Because of the combinatorial increase in the number of parameters introduced by higher-order interactions, only terms up to third order were included. For readability, the Pauli symbol $\sigma$ is omitted.}
\begin{tabular}{c c c}
\hline
fully visible & 2 hidden units\\
\hline
Z ZZ  & Z ZZ \\
Z ZZZ & Z ZZZ \\
Z ZZ ZZZ & Z X ZZ \\
- & Z X ZZZ \\
- & Z X XX ZZZ  \\
- & Z X XX ZZ ZZZ  \\
\hline
\end{tabular}
\label{tab:pauli_interactions_terms}
\end{table}

The expressivity of a QBM depends not only on its connectivity and number of units, as in the classical case, but also on the operator structure of its Hamiltonian. Hamiltonians composed exclusively of commuting $Z$-type terms remain diagonal in the computational basis and therefore retain an essentially classical structure. Noncommuting interactions can instead introduce genuinely quantum correlations and thereby enlarge the representational capabilities of the model. For readability, we omit the Pauli symbol $\sigma$ throughout the remainder of this work. Thus, $Z$ and $X$ denote $\sigma^z$ and $\sigma^x$, respectively, while $ZZ$ and $XX$ denote $\sigma^z\sigma^z$ and $\sigma^x\sigma^x$. The same notation is used in all subsequent figures and tables.

A commonly considered noncommuting extension is the transverse-field Ising Hamiltonian employed in the original QBM formulation of Ref.~\cite{amin2018quantum}, which combines $Z$-type interactions with single-qubit $X$ terms. Although this Hamiltonian was initially conjectured not to be universal for adiabatic quantum computation~\cite{biamonte2008realizable}, more recent results have established its universality and polynomial equivalence to the gate model~\cite{2026arXiv260701227W}. The corresponding construction, however, can require substantial polynomial overhead in qubit number, evolution time, and interaction strength. This motivates considering richer interaction sets that may provide greater expressivity within smaller model architectures. In particular, Ref.~\cite{biamonte2008realizable} showed that Hamiltonians containing $Z$, $X$, $ZZ$, and $XX$ interactions can support universal adiabatic quantum computation when combined with suitable auxiliary qubits, perturbative constructions, and energy penalties. While these additional mechanisms are not part of the QBM architecture considered here, the result motivates the inclusion of both commuting and noncommuting interaction terms when investigating model expressivity.

Accordingly, the QBM Hamiltonians considered in this work may contain $Z$, $X$, $ZZ$, and $XX$ terms on the hidden units, while interactions involving visible units are restricted to $Z$-type operators. This restriction follows from the training considerations discussed in Sec.~\ref{sec:background:qbm}, since the employed training procedure does not support the optimization of non-diagonal operators acting on visible units. Non-diagonal visible-unit terms may nevertheless be introduced as fixed hyperparameters. We therefore additionally evaluate single-qubit $X$ terms on the label units as fixed hyperparameters, with the corresponding results reported in Appendix~\ref{sec:appendix}. For higher-order interactions, we restrict the model to third-order $ZZZ$ terms. Given the large number of model configurations evaluated in this work and the available computational resources, considering additional higher-order interaction types would substantially increase the computational requirements of the experiments.

We exclude $Y$-type interactions from the present study. Real-valued Hamiltonians are sufficient for universal constructions~\cite{biamonte2008realizable}, indicating that the considered combination of $X$- and $Z$-type operators already provides a sufficiently rich interaction space for the objectives of this work. The interaction terms investigated here and their corresponding interaction orders are summarized in Table~\ref{tab:pauli_interactions_terms}.

\section{Results}

\subsection{Experimental Setup}
In this work, we investigate whether increasing model complexity through higher-order interactions offers advantages over the conventional approach of increasing the number of units. Specifically, we examine how these two strategies affect expressivity, training speed, nonlinear classification accuracy, and qubit efficiency. To enable a systematic comparison, we consider two complementary settings: parameter-matched models with different numbers of units and interaction structures, and unit/qubit-matched models with different numbers and orders of interactions. Although differences in parameter or unit count cannot always be avoided, we ensure that at least one of these quantities is matched in each comparison. Together, these settings allow us to assess whether higher-order interactions can provide comparable or improved expressive and nonlinear modeling capabilities with fewer qubits, while also evaluating their effects on training behavior and convergence.

Implementing these settings on quantum hardware using GQET would require sufficiently deep coherent circuits to realize the polynomial approximation of the Gibbs operator. As the execution of such deep QSP-type circuits on noisy quantum hardware remains challenging without fault tolerance~\cite{kikuchi2023realization}, an accurate hardware implementation was not feasible within the computational resources available for this work. At the same time, classically simulating the complete GQSP circuit is itself computationally demanding. Exact state-vector simulation requires storing the state of all system and ancillary qubits, leading to an exponential memory overhead with increasing qubit count, while the simulation time additionally grows with the number of circuit operations and therefore with circuit depth~\cite{jones2019quest}. These requirements can quickly exceed the resources of conventional hardware and may necessitate large-scale high-performance computing resources. We therefore adopt a numerical approach that directly evaluates the target transformation.

Approximating the exponential $e^{-\beta H}$ for the Gibbs-state with error $\epsilon$ requires a polynomial degree scaling as given in Eq.~\ref{eq:gibbs_polynomial_degree}. Consequently, for fixed inverse temperature $\beta$, increasing the approximation accuracy incurs at most a logarithmic increase in the required polynomial degree and, hence, in the number of GQSP steps. On fault-tolerant quantum hardware, increasingly accurate approximations of the Gibbs operator can therefore be achieved with comparatively modest asymptotic overhead. This suggests that the finite-degree approximation error does not constitute a fundamental limitation of the GQSP-based approach.

We therefore replace the explicit circuit implementation with a classical numerical evaluation of the target operation, namely the matrix exponential $e^{-\beta H}$. This direct evaluation eliminates the polynomial approximation error associated with a finite-degree GQSP implementation and thus corresponds to the ideal target transformation. Although exact numerical evaluation is feasible only for small quantum systems, it provides a suitable setting for investigating the proposed QBM extension and the behavior expected from a sufficiently accurate GQSP-based Gibbs-state preparation procedure.

\subsubsection{Dataset}
\label{sec:dataset}

To evaluate the proposed HOQBM framework in terms of expressivity, training speed, nonlinear classification accuracy, and qubit efficiency, we consider two datasets. To specifically assess nonlinear decision-making capability alongside expressivity and training behavior, we first use the circles dataset, which is synthetically generated using the scikit-learn library~\cite{scikit-learn}. The dataset consists of two concentric circles in a two-dimensional feature space, making it well suited for evaluating and visualizing nonlinear classification behavior. We generate 1000 samples with a noise level of 0.15 to increase the difficulty of the classification task. The distance factor between the inner and outer circles is set to 0.1, resulting in closely spaced class boundaries.

To assess the maximum expressivity achievable with the minimal number of units, we additionally consider fully visible models with no hidden units. This requires a higher-dimensional input space that provides a sufficient number of visible units to construct a meaningful range of higher-order interactions. For this purpose, we use the Cleveland Heart Disease dataset from the UCI Machine Learning Repository~\cite{asuncion2007uci}. This medical tabular dataset provides a realistic classification task with nonlinear structure while remaining sufficiently small for the computational constraints of our experimental setting. The original target variable distinguishes between the absence of heart disease and four levels of disease severity. In our setup, we reduce the task to binary classification, distinguishing between the presence and absence of heart disease, following the commonly used formulation of the Cleveland dataset in which target values (1)–(4) are grouped into a single disease-present class~\cite{asuncion2007uci}. The input data includes both continuous numerical and categorical variables. To represent the categorical variables, we apply one-hot encoding and omit the first encoded category to avoid redundant representations. This preprocessing increases the number of input features from 13 to 20.

Both datasets are split into training, validation, and test sets using a 70/15/15\% split.

\subsubsection{Hyperparameter}
\label{sec:hyperparam}

\begin{table}[t]
\centering
\caption{Chosen hyperparameters for optimization and their corresponding ranges.}
\begin{tabular}{c c c c}
\hline
dataset & batch size & learning rate  & temperature \\
\hline
circles & $2^1, \cdots, 2^9$ & $0.0005 - 0.5$  & $1.0 -6.0$ \\
UCI heart disease& $2^1, \cdots, 2^7$ & $0.0005 - 0.5$  & $1.0 -6.0$ \\
\hline
\end{tabular}
\label{tab:hyper_ranges}
\end{table}

To ensure a fair comparison, the hyperparameters of each model are optimized using Bayesian search with the Weights \& Biases framework~\cite{wandb}. The optimized hyperparameters and their corresponding search ranges are summarized in Table~\ref{tab:hyper_ranges}. Each model is evaluated over 100 optimization runs for the circles dataset and 50 runs for the UCI Heart Disease dataset, with each configuration averaged over 10 random seeds. The best-performing hyperparameter configurations are reported in Table~\ref{tab:hyper_results}. For simplicity, the $\sigma$ symbol is omitted.

All models use two label units, $v^{(y)}$, to represent the one-hot encoded class label, thereby enabling interactions between dynamical units. For the circles dataset, the two-dimensional input is represented by two visible input units, $v^{(x)}$, corresponding to the features $x_1$ and $x_2$, which are encoded according to Eq.~\ref{eq:qbm_hamilextended_Wdilde}. With only two input units, the number of additional trainable parameters that can be introduced through higher-order interactions in fully visible models is strongly limited. We therefore evaluate fully visible models only on the UCI Heart Disease dataset, which provides 20 input units and thereby allows a substantially larger set of higher-order interaction terms.

\begin{table}[t]
\centering
\caption{Best hyperparameter configurations identified through the optimization procedure described in Sec.~\ref{sec:hyperparam}. For the circles dataset, all models use two hidden units except for the baseline with five hidden units, indicated by ``5h''. For the UCI Heart Disease dataset, all models are fully visible except for the baseline with six hidden units, indicated by ``6h''.}
\begin{tabular}{c c c c}
\hline
Hamiltonian configuration & batch size & learning rate & temperature \\
\hline

\multicolumn{4}{c}{\textit{Circles dataset}} \\
\hline
Z ZZ & $2$ & $0.1191$ & $1.2767$ \\
Z X ZZ & $4$ & $0.1691$ & $1.2767$ \\
Z X XX ZZ & $4$ & $0.1568$ & $1.5619$ \\
Z ZZZ & $2$ & $0.2024$ & $3.0314$ \\
Z X ZZZ & $2$ & $0.2024$ & $3.0314$ \\
Z X XX ZZZ & $8$ & $0.4933$ & $5.1121$ \\
Z X XX ZZ ZZZ & $2$ & $0.3697$ & $1.9780$ \\
5h Z ZZ & $4$ & $0.2348$ & $5.9466$ \\

\hline
\multicolumn{4}{c}{\textit{UCI Heart Disease dataset}} \\
\hline
Z ZZ & $128$ & $0.4962$ & $1.3096$ \\
Z ZZZ & $2$ & $0.2024$ & $3.0314$ \\
Z ZZ ZZZ & $8$ & $0.0736$ & $1.9925$ \\
6h Z ZZ & $128$ & $0.2411$ & $1.5677$ \\

\hline
\end{tabular}
\label{tab:hyper_results}
\end{table}

Because the experiments require evaluating a large number of model configurations under shared computational constraints, simulation cost is an important consideration. In particular, adding hidden units substantially increases the runtime. We therefore restrict the investigation of noncommuting interaction terms to models with two hidden units. This configuration supports all interaction structures considered in this work while remaining sufficiently small for efficient simulation.

The trainable parameters associated with each interaction type are initialized independently. For each Pauli term, the corresponding parameters are sampled from a uniform distribution and subsequently centered by subtracting their empirical mean. This initialization breaks symmetries between otherwise equivalent connections while ensuring that the parameter distributions are centered.


\subsection{Circles Results}

\begin{figure*}[t]
    \centering
    \includegraphics[width=0.495\textwidth]
    {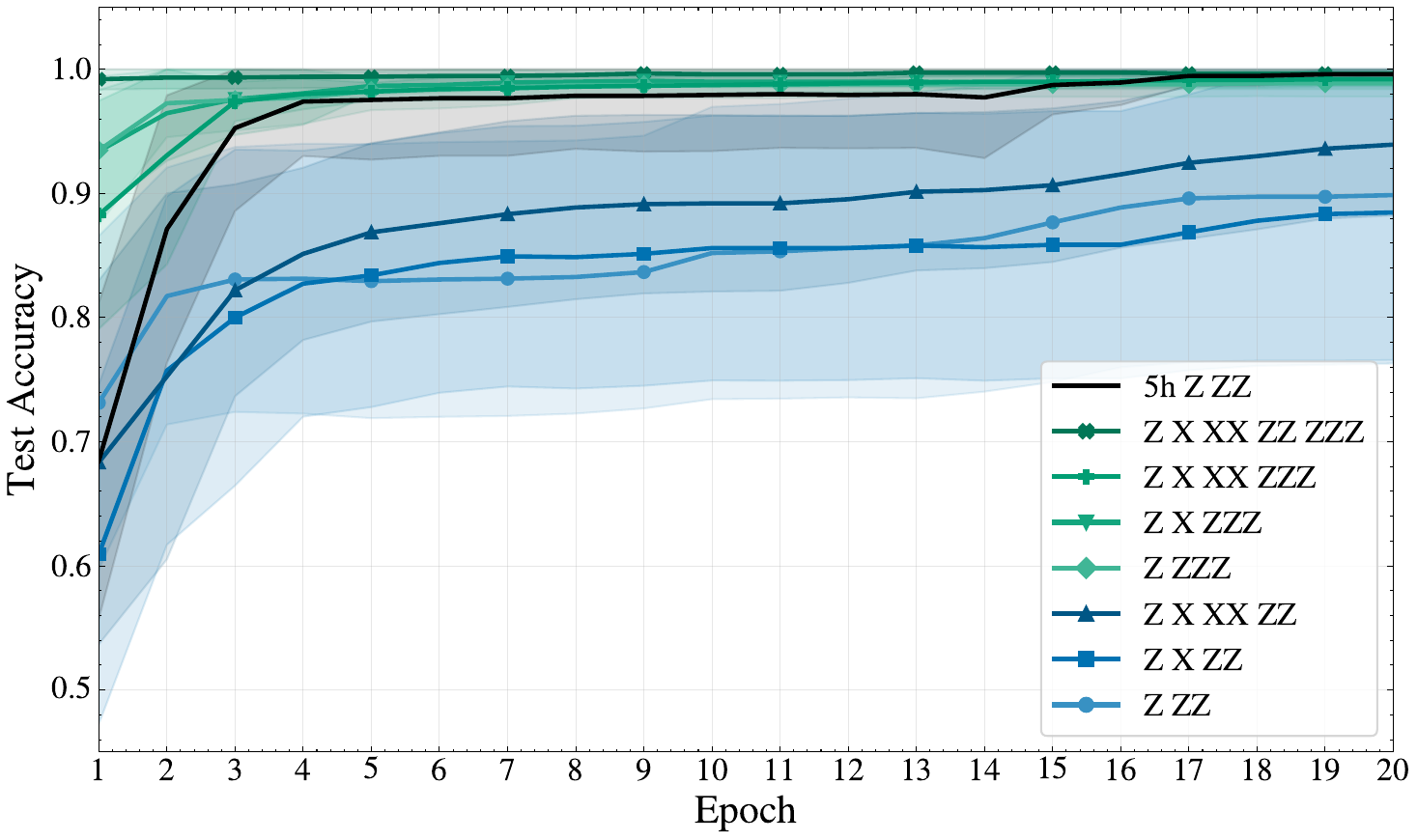}%
    \includegraphics[width=0.495\textwidth]
    {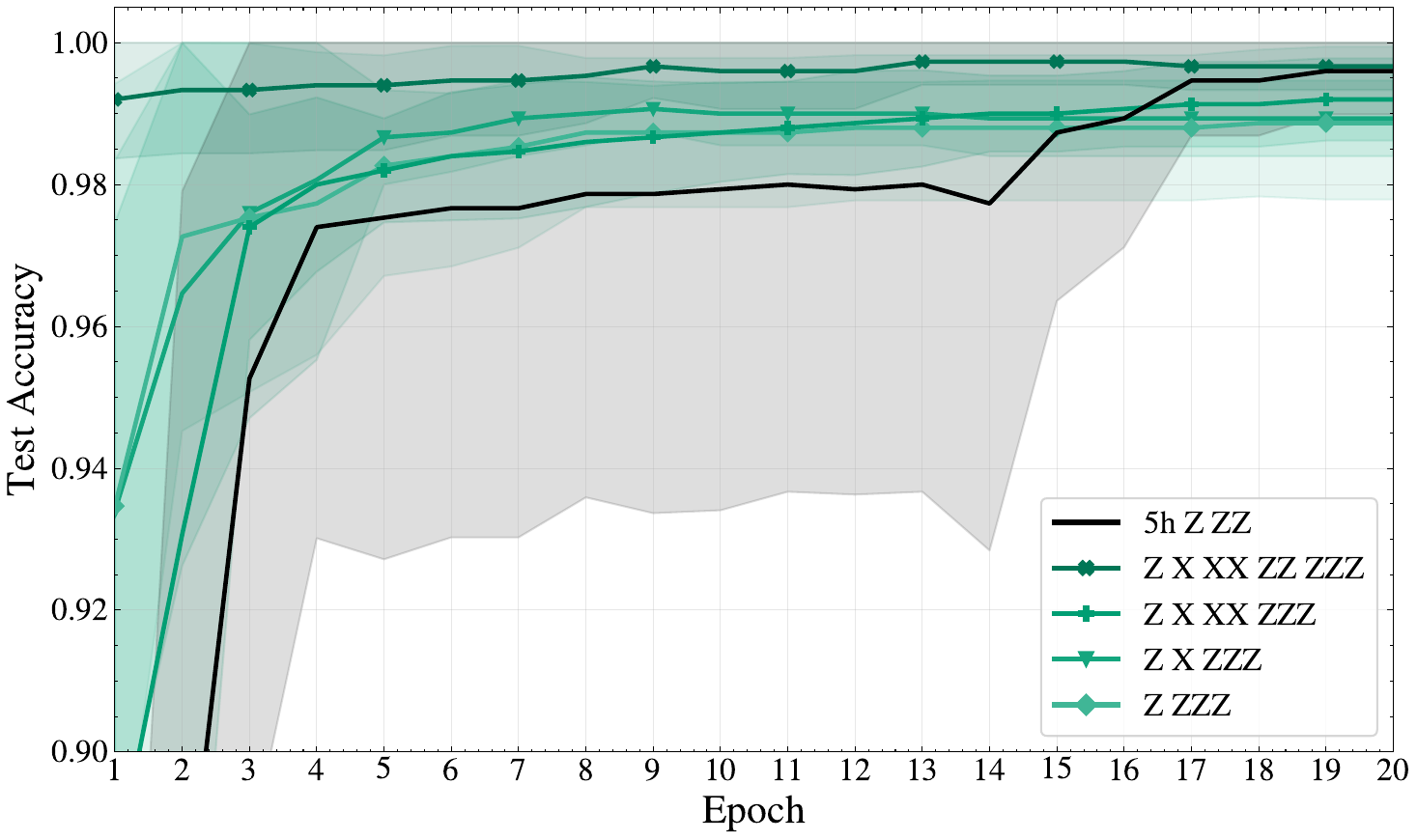}

    \caption{
    Test accuracies against training epochs for the circles dataset.
    Left: all investigated model configurations.
    Right: magnified comparison of the higher-order models.
    Solid lines show the average across seeds and shaded regions indicate the standard deviation.
    }
    \label{fig:circles_acc_comparison}
\end{figure*}

\begin{figure*}[t]
    \centering
    \includegraphics[width=0.495\textwidth]
    {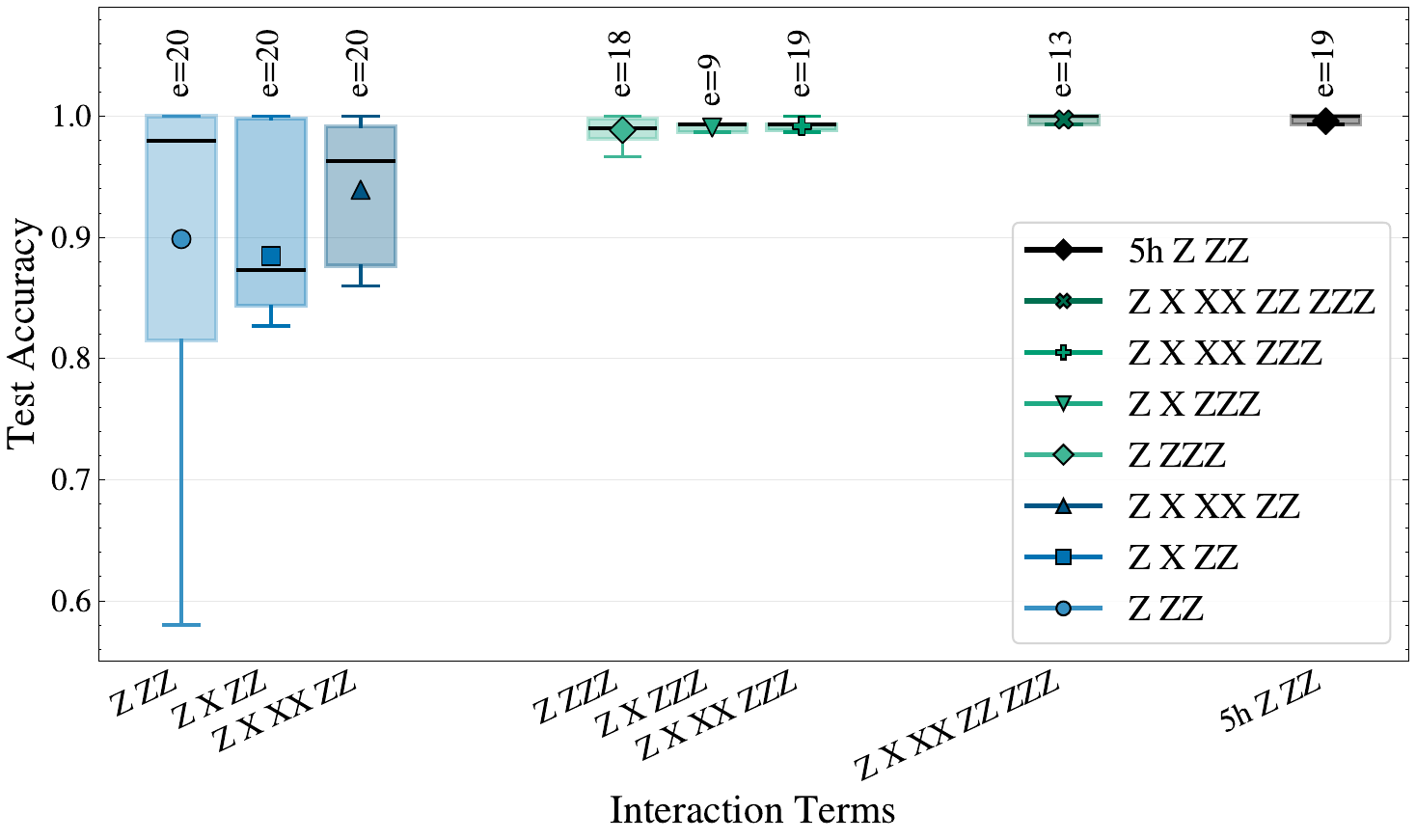}%
    \includegraphics[width=0.495\textwidth]
    {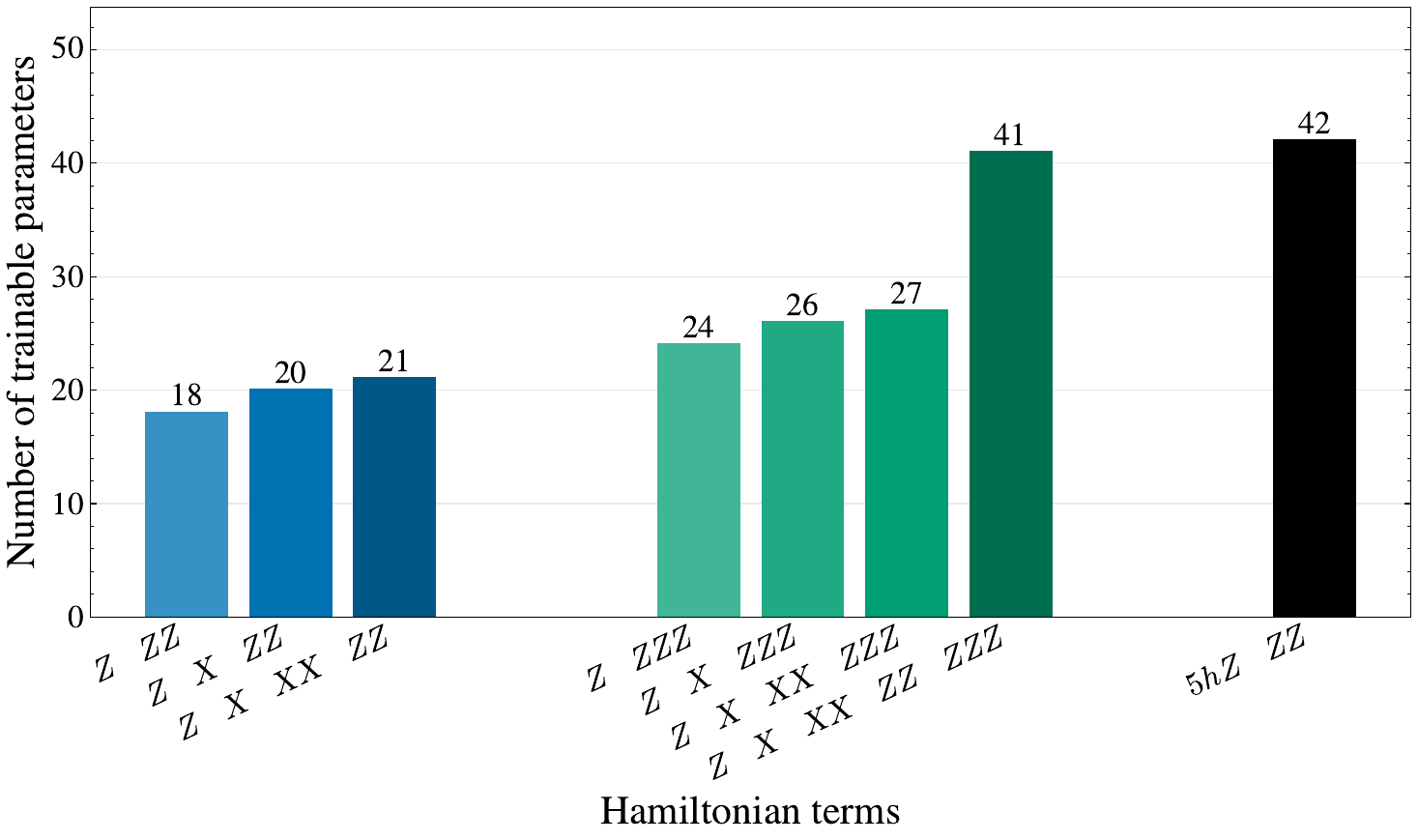}

    \caption{
    Circles-dataset summary plots.
    Left: test accuracies at the best overall training epoch $e$; markers indicate the average and the black horizontal line the median.
    Right: number of trainable parameters of the investigated circles models.
    }
    \label{fig:circles_box_param}
\end{figure*}

\begin{figure*}[t]
    \centering
    \includegraphics[width=0.495\textwidth]
    {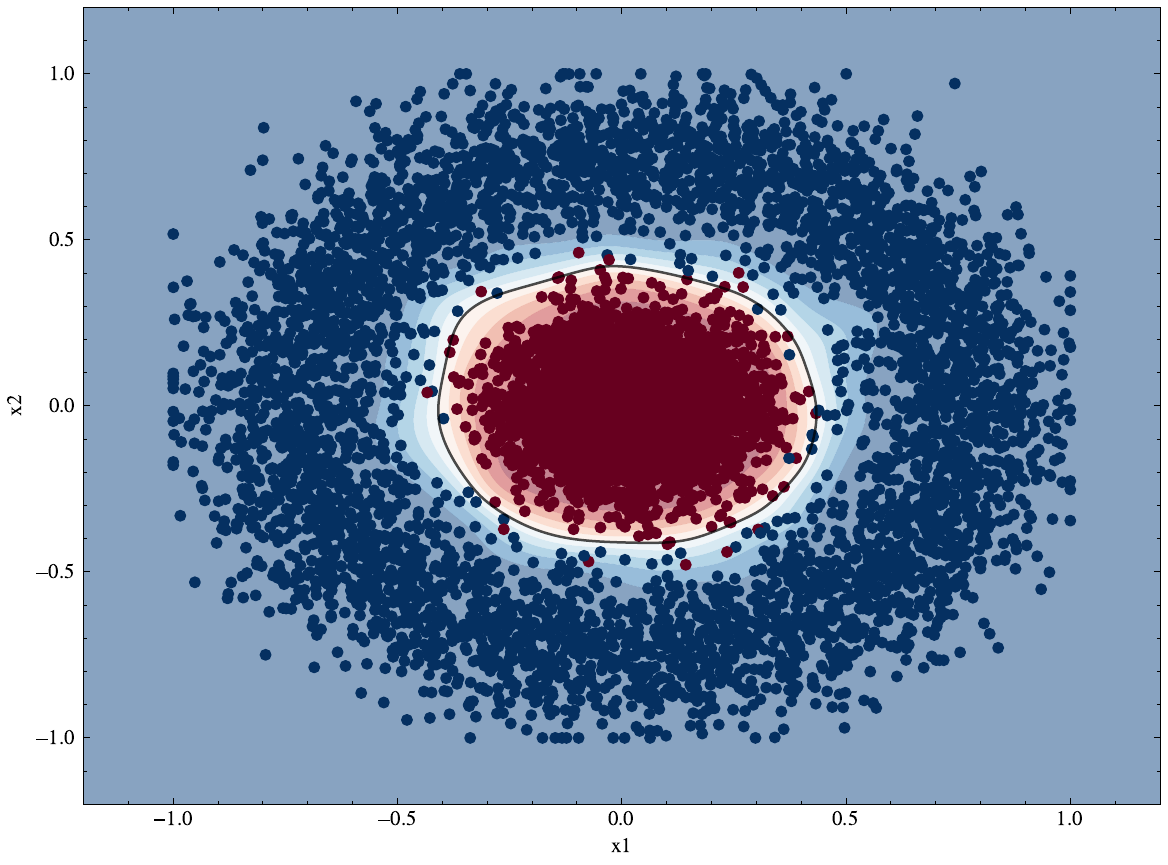}%
    \includegraphics[width=0.495\textwidth]
    {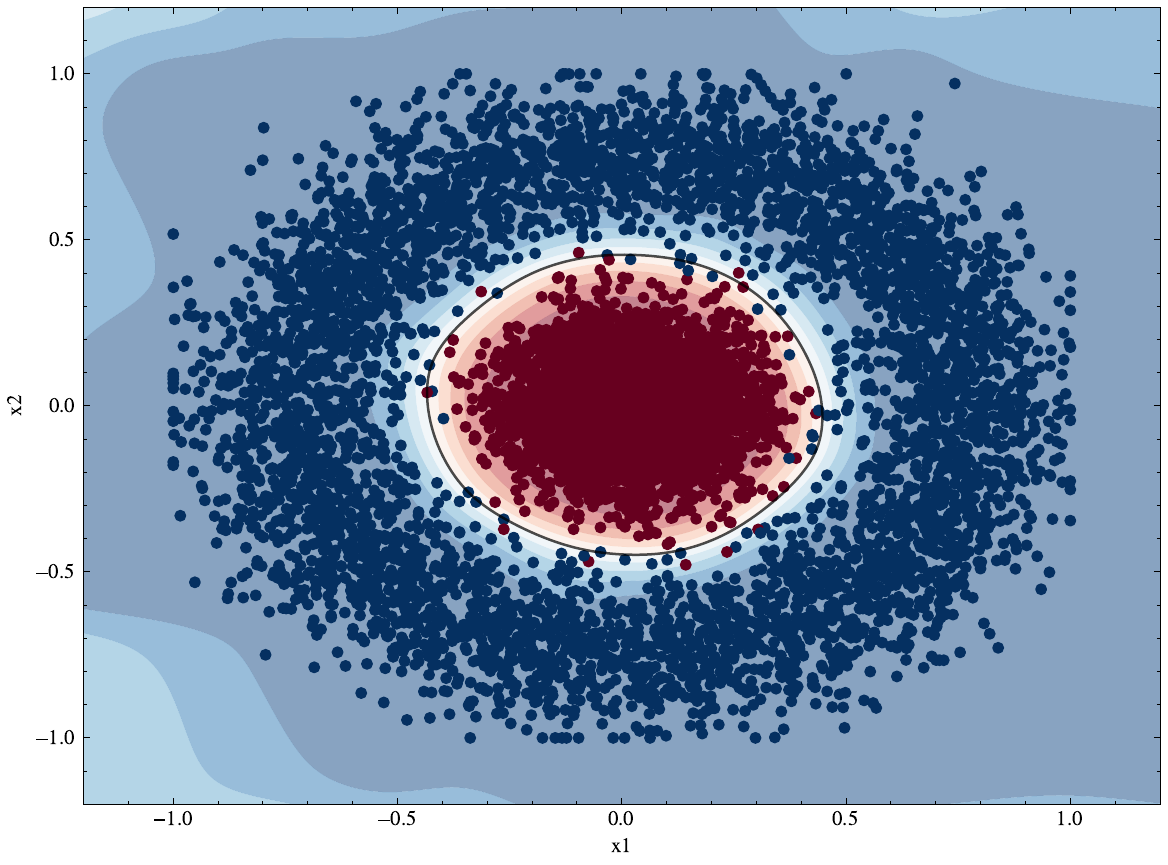}

    \caption{
    Mean decision boundaries across seeds for the circles dataset.
    Left: 2-hidden-unit $(Z,X,XX,ZZ,ZZZ)$ model.
    Right: 5-hidden-unit $(Z,ZZ)$ baseline model.
    The background shows the class margin averaged over all seeds,
    while the black contour indicates the zero-margin decision boundary.
    Scatter points show the combined training, validation, and test samples
    from all splits.
    }
    \label{fig:circles_boundary}
\end{figure*}

Initial insights into the expressivity, training speed, qubit efficiency, and, in particular, the nonlinear decision-making capability of the proposed QBM architectures can be obtained from their average performance on the circles dataset. In addition to classification accuracy, we consider the number of training epochs required to reach this performance. We therefore first analyze the test-set classification accuracy after each training epoch. As shown in Fig.~\ref{fig:circles_acc_comparison} (left), models including third-order interactions are depicted in different shades of green, while second-order models are shown in shades of blue. To highlight the differences among the third-order configurations, a magnified view is provided in Fig.~\ref{fig:circles_acc_comparison} (right).

In this comparison, all model classes use the same number of hidden units, namely two, and model complexity is increased solely through the choice of interaction terms. Although the number of trainable parameters differs substantially between configurations, the comparison remains appropriate because all models use the same number of units and therefore require the same number of model qubits. We additionally compare these architectures with a baseline in which model complexity is increased by adding hidden units. This reflects the commonly used strategy in, for example, quantum annealing-based QBMs, where model capacity is typically increased through additional hidden units and off-diagonal trainable terms are absent. As these QBM formulations are among the most extensively studied, we consider this an appropriate reference point. The baseline contains five hidden units, is shown in black, and approximately matches the number of trainable parameters of the largest third-order configuration, $(Z, X, XX, ZZ, ZZZ)$. Overall, the number of trainable parameters ranges from 18 to 21 for the second-order models and from 24 to 41 for the third-order models, as shown in Fig.~\ref{fig:circles_box_param} (right). The shaded regions indicate the standard deviation across seeds.

A clear difference emerges between the second-order models with two hidden units and their third-order counterparts. The best second-order configuration with two hidden units, $(Z, X, XX, ZZ)$, achieves an average accuracy of only 93.9\% after the final epoch. In contrast, the corresponding third-order model, $(Z, X, XX, ZZ, ZZZ)$, already surpasses this value after the first epoch, reaching an average accuracy of 99.2\%. Its peak accuracy of 99.7\% is reached after 13 epochs. Even relative to the five-hidden-unit baseline, which contains only commuting terms and therefore effectively represents a classical system, the third-order model exhibits substantially faster learning. The five-hidden-unit model reaches its peak accuracy of 99.6\% only after 18 epochs. Although the difference in peak performance is negligible, the baseline therefore requires considerably more training to attain comparable accuracy.

More generally, all third-order models outperform all second-order models after the first epoch, including the five-hidden-unit baseline. A further difference is evident in the variability across random seeds. Throughout training, as well as at the epoch of peak accuracy shown in Fig.~\ref{fig:circles_box_param} (left), all second-order models with two hidden units exhibit substantially greater variance than the third-order models. This behavior may be related to their smaller number of trainable parameters, as the effect is less pronounced for the five-hidden-unit second-order configuration.

Another key objective of this work is to examine the decision boundaries learned by the different architectures. To this end, we plot the mean decision boundary across seeds for the best-performing third-order model, $(Z, X, XX, ZZ, ZZZ)$, and compare it with that of the five-hidden-unit $(Z, ZZ)$ model. As shown in Fig.~\ref{fig:circles_boundary}, the third-order model, using substantially fewer hidden units, successfully separates the two classes.

\subsection{UCI Results}

\begin{figure*}[t]
    \centering
    \includegraphics[width=0.495\textwidth]
    {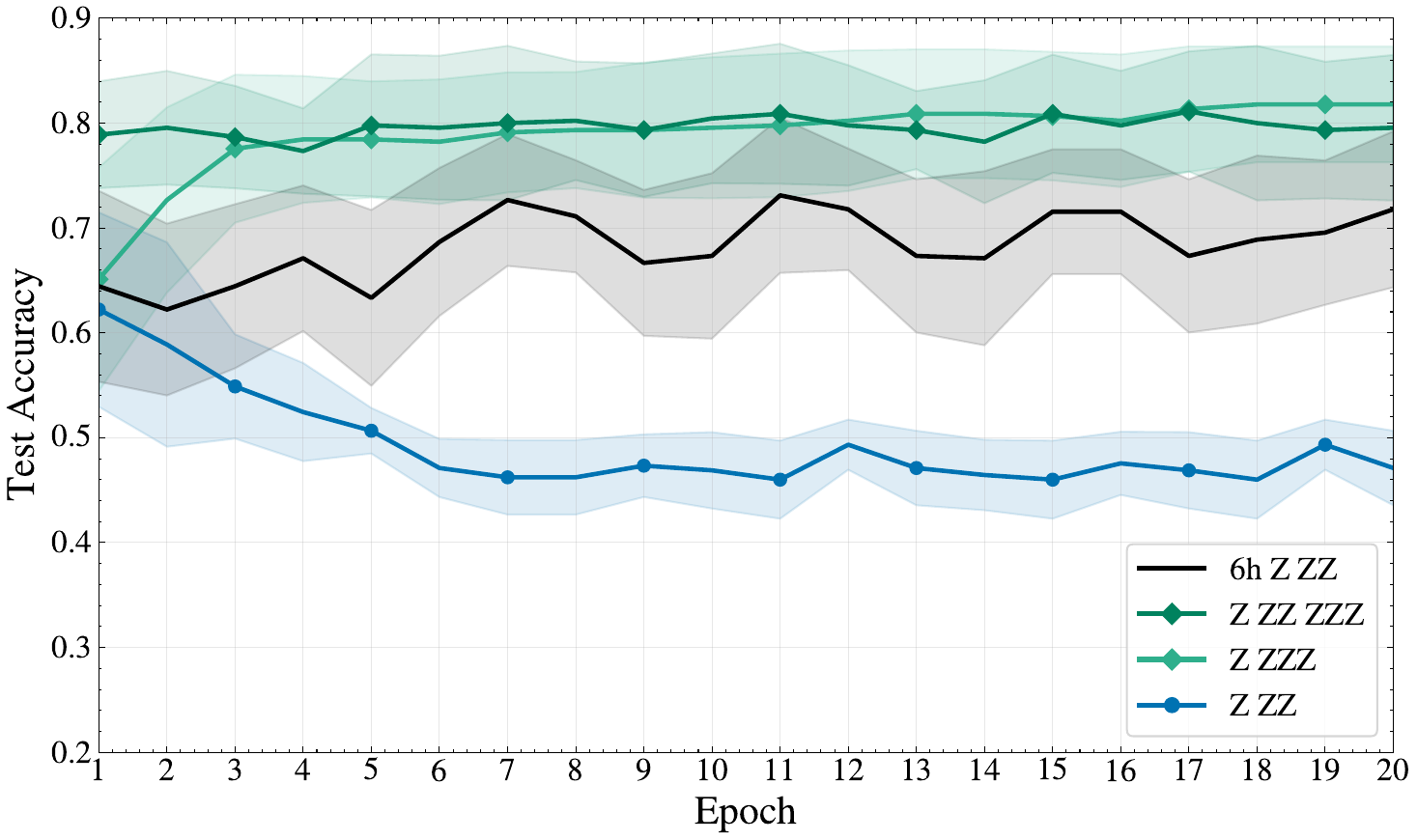}%
    \includegraphics[width=0.495\textwidth]
    {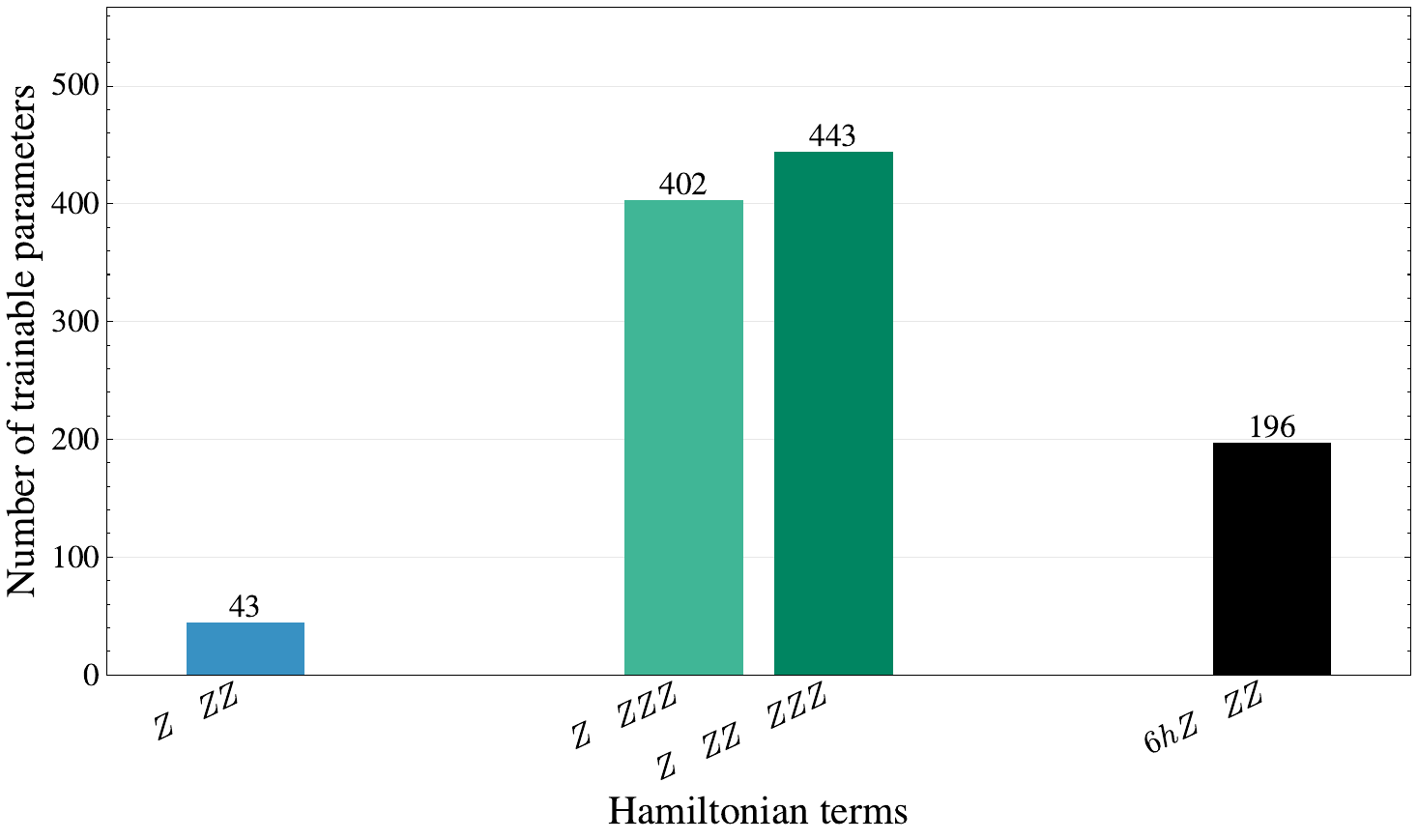}

    \caption{
    UCI Heart Disease results.
    Left: test accuracies against training epochs.
    Solid lines show the average across seeds and shaded regions indicate the standard deviation.
    Right: number of trainable parameters of the investigated models.
    }
    \label{fig:uci_acc_and_param}
\end{figure*}

\begin{figure}[t]
    \centering
    \includegraphics[width=\linewidth]
    {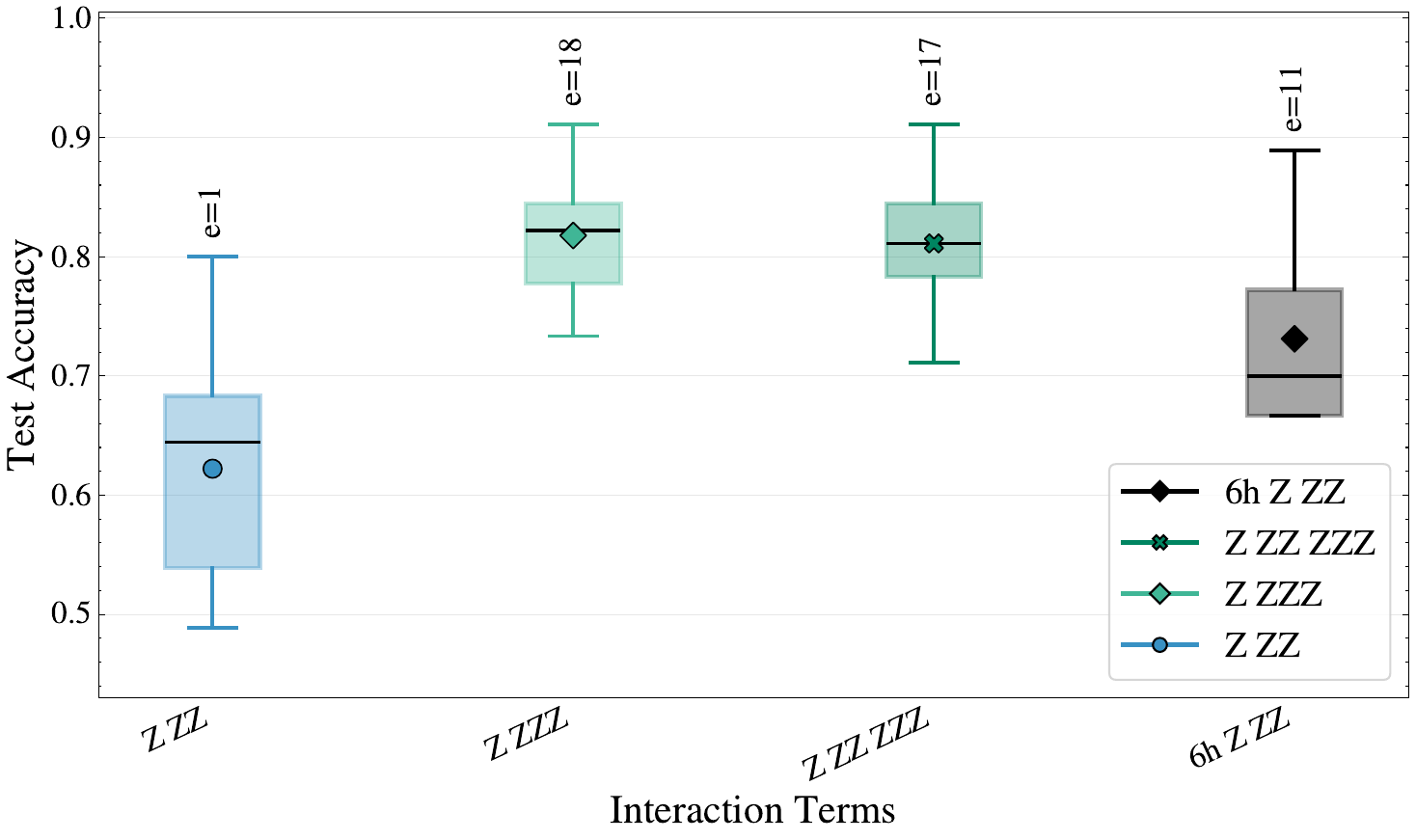}
    \caption{
    Test accuracies at the best overall training epoch $e$ for the UCI Heart Disease dataset.
    Markers visualize the average and the black horizontal line the median.
    }
    \label{fig:acc_box_UCI}
\end{figure}

Since the proposed framework allows the number of trainable parameters to be increased without requiring additional qubits or hidden units, a natural next step is to investigate whether this property also extends to fully visible models. For this purpose, we consider models without hidden units and evaluate them on the UCI Heart Disease dataset. Unlike the two-dimensional circles dataset, the preprocessing procedure described in Section~\ref{sec:dataset} yields 20 input variables for the UCI dataset. This higher dimensionality allows the parameter count to be varied more extensively through higher-order interactions, making the dataset well suited for evaluating the proposed approach in the fully visible setting.

We again compare the average accuracy of all models across training epochs in Fig.~\ref{fig:uci_acc_and_param} (left), while their best overall performance is summarized in Fig.~\ref{fig:acc_box_UCI}. In contrast to the circles experiment, the baseline considered here differs primarily in that it includes hidden units. The largest configuration that remained computationally feasible within the available simulation resources consisted of six hidden units. This baseline contains 196 trainable parameters. By comparison, incorporating third-order interactions into the fully visible models already results in more than 400 trainable parameters, as shown in Fig.~\ref{fig:uci_acc_and_param}(right). Although the parameter counts are therefore not matched, the comparison remains useful for contrasting two different strategies for increasing model complexity: adding hidden units and introducing higher-order interactions.

Similar to the results obtained on the circles dataset, all models containing third-order interactions outperform the second-order models throughout training, as shown in Fig.~\ref{fig:uci_acc_and_param}. Notably, the performance of the fully visible second-order model, shown in light blue, deteriorates after the first epoch. This behavior may be related to its comparatively small model size of only 43 trainable parameters. Although the difference in parameter count is more pronounced than in the circles experiment, the fully visible models still use the same number of units and therefore the same number of model qubits. Moreover, even after introducing additional hidden units, the baseline model shown in black does not reach the performance of the third-order configurations. This indicates that higher-order models may scale more efficiently than the conventional second-order approach, as the largest second-order model that remained feasible in our simulations contained only about half as many trainable parameters as the higher-order configurations.

Considering the best overall performance, the third-order models again achieve the highest accuracies. The $(Z, ZZ, ZZZ)$ configuration reaches 81.1\% after 17 epochs, while the $(Z, ZZZ)$ configuration reaches 81.2\% after 18 epochs. Unlike on the circles dataset, however, no clear trend is observed in the standard deviation across seeds. These results are competitive with previously reported baselines for the UCI Heart Disease dataset, including classical neural network models and other traditional machine-learning approaches~\cite{asuncion2007uci}. Higher accuracies ranging from 91.1\% to 97.78\% have been reported using more elaborate hybrid pipelines that combine neural networks with additional preprocessing, feature weighting or selection, and SVM-based classification~\cite{kamal2026hybrid,samuel2017integrated}.

\section{Conclusion}

In this work, we investigated whether increasing the model complexity of Quantum Boltzmann Machines (QBMs) through higher-order interactions can provide advantages over the conventional strategy of increasing the number of hidden units, particularly with respect to expressivity, training speed, classification performance, and qubit efficiency. To this end, we introduced Higher-Order Quantum Boltzmann Machines (HOQBMs), which extend conventional QBMs through higher-order interaction terms combined with noncommuting operators. Within this framework, model expressivity can be increased through additional interaction structures without necessarily requiring additional hidden units or qubits.

We further discussed the training of these models using Generalized Quantum Eigenvalue Transformation (GQET), which, as we show, can avoid the nested variational state-preparation loops required by several alternative Gibbs-state preparation approaches. This method remains particularly attractive for higher-order models because the additional ancilla overhead of the block encoding grows only mildly, although the corresponding circuit depth may increase as additional interaction terms are introduced. However, this increase may be partially offset by the reduction in model size enabled by HOQBMs, since comparable or greater model expressivity can be achieved with fewer units and qubits. Moreover, the required GQSP phase factors can be determined classically in almost linear time $\tilde{O}(d)$ in the polynomial degree, while the resulting circuit depth scales linearly with $d$ and the depth of the underlying block encoding. 

Using an efficient numerical evaluation of the target Gibbs operator, we demonstrated that the proposed model structures can retain strong expressive and nonlinear decision-making capabilities while requiring fewer units and qubits. Across the datasets considered in this work, models incorporating third-order interactions consistently outperformed their corresponding second-order configurations in terms of average classification accuracy and the number of training epochs required to achieve comparable performance. These results indicate that HOQBMs may provide a promising route toward expressive QBM architectures with comparatively small unit and qubit counts. This is particularly relevant in view of the substantial resource requirements associated with realizing fault-tolerant logical qubits. Higher-order interactions therefore offer an alternative means of utilizing the available qubits more effectively.

Given the potential benefits in both efficiency and performance, several directions remain for future work. The purpose of this study was to determine whether higher-order interactions improve QBMs relative to conventional second-order architectures in terms of expressivity, training behavior, classification performance, and qubit efficiency. Competing with state-of-the-art classical machine-learning methods was beyond the scope of this work. Our goal was instead to investigate whether higher-order interactions provide a promising way to improve the design and performance of QBMs. A systematic comparison with established classical and QML approaches therefore represents an important next step.

Due to the computational resources available in this study, the proposed architectures could only be investigated on synthetic and small-scale real-world datasets. Future work should therefore evaluate HOQBMs on larger and more complex datasets.

Furthermore, introducing unrestricted $k$th-order interactions can lead to an $O(n^k)$ growth in the number of possible trainable parameters. Developing methods to control this growth represents another important direction for future research. Restricting higher-order interactions to selected subsets of units, using local or windowed connectivity patterns similar to those found in convolutional architectures, or introducing other structured interaction schemes could offer more scalable ways to retain the advantages of higher-order models while potentially incorporating useful inductive biases from the underlying data distribution.

Finally, this work focused exclusively on discriminative classification tasks. In this setting, the number of dynamical visible quantum units associated with the output is limited to the number of label units, while the visible input units enter the Hamiltonian through their corresponding interaction strengths. Generative applications impose different requirements because visible units must explicitly represent the generated data. How arbitrary higher-order interactions affect expressivity, trainability, and resource requirements in such generative QBM architectures therefore remains an open question.

Overall, the results demonstrate that higher-order interactions can improve both the predictive performance and training behavior of QBMs while allowing comparable or greater model expressivity to be achieved with fewer quantum units. HOQBMs therefore provide a promising direction for constructing more qubit-efficient and expressive QBM architectures.

\section*{Code Availability}

The source code used in this work is publicly available in the
\href{https://github.com/Mark-Seebode/Higher_Order_QBM}{HOQBM GitHub repository}.

\begin{acknowledgments}
This work has been supported by the LMU Sustainability Fund (EfOiE), the BMFTR (QuCUN, QuaRDS, Q-NextGrid, IgnisQNC), and the Bavarian StMWi (6GQT). The sole responsibility for the report’s contents lies with the authors.
\end{acknowledgments}

\appendix

\section{X-terms as Hyperparameter for Visible Units}\label{secA1}

\label{sec:appendix}
\begin{figure}
    \centering
    \includegraphics[width=0.85\columnwidth]{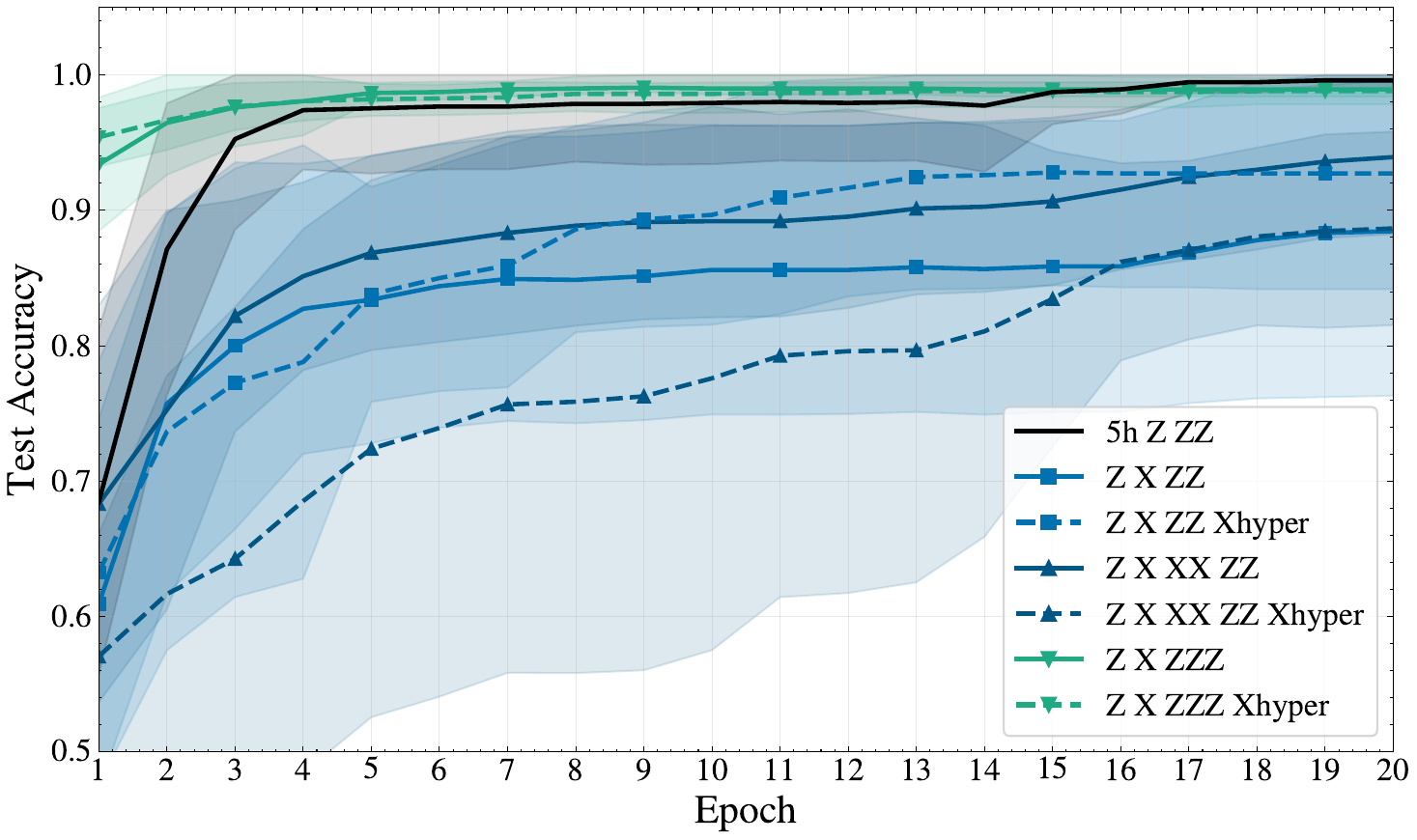}

    \caption{Accuracies of the circles models with the best identified hyperparameter settings on the test set with $X$ terms on visible units also optimized as hyperparameters. Solid lines show the average and transparent areas the standard deviation. Dashed lines are used for the models including $X$ terms in the hyperparameter optimization.}
    \label{fig:circles_xhyper}
\end{figure}

As discussed in Section~\ref{sec:background:qbm}, non-diagonal operators acting on visible units cannot be optimized using the same gradient-based update rule as the remaining Hamiltonian parameters. Nevertheless, we performed an additional exploratory experiment in which single-qubit $\sigma^x$ terms on the visible units were treated as fixed hyperparameters rather than trainable parameters. In the Bayesian search, these values were sampled from the interval $[-1,1]$ and optimized along with the hyperparameters described in Section~\ref{sec:hyperparam}. The goal of this experiment is to test whether fixed off-diagonal visible-unit contributions can improve the effective model Hamiltonian, despite not being directly trainable.

The resulting models are shown in Fig.~\ref{fig:circles_xhyper}. Dashed lines denote the configurations in which visible-unit $X$ terms were included as hyperparameters, while solid lines show the corresponding models without this additional hyperparameter choice. Overall, the results do not show a consistent improvement from including these terms. In some configurations, the hyperparameter-optimized $X$ terms lead to similar performance as the corresponding baseline model, while in others, they slightly underperform. Therefore, we do not consider these results conclusive evidence that fixed visible-unit $X$ terms systematically improve the model.

For this reason, the main evaluation focuses on the Hamiltonian configurations without these additional visible unit $X$ hyperparameters. A more systematic investigation of non-diagonal visible-unit contributions, potentially with alternative training rules or different clamping procedures, is left for future work.

\bibliography{sn-bibliography}

\end{document}